\documentclass[11pt,letterpaper]{article}
\usepackage[T1]{fontenc}
\usepackage[left=24.5mm,right=24.5mm,top=24mm,bottom=25mm,headheight=18pt,headsep=7mm,footskip=12mm]{geometry}
\usepackage{amsmath,amssymb,amsthm,mathpazo}
\usepackage[scaled=.9]{helvet}
\usepackage{xcolor,booktabs,tabularx,fancyhdr,hyperref}
\hypersetup{pdftitle={Memory and Sample Complexity of Learning Parities and Boolean Polynomials},pdfauthor={Saman Farhat and Farzad Didehvar},bookmarksopen=true,hidelinks}
\newtheorem{thm}{Theorem}
\newtheorem{lem}[thm]{Lemma}
\newtheorem{cor}[thm]{Corollary}
\newtheorem{prop}[thm]{Proposition}

\theoremstyle{definition}
\newtheorem{defn}{Definition}[section]
\newtheorem{example}[defn]{Example}
\theoremstyle{remark}
\newtheorem{remark}[defn]{Remark}
\newcommand{\FF}{\mathbb F_2}
\newcommand{\E}{\mathbb E}
\newcommand{\eps}{\varepsilon}
\newcommand{\ind}{\mathbf 1}
\newcommand{\cc}[1]{\lceil #1\rceil}
\newcommand{\ff}[1]{\lfloor #1\rfloor}

\newcommand{\arxref}[1]{\href{https://arxiv.org/abs/#1}{arXiv:#1}}
\newcommand{\head}[1]{\par\medskip\noindent\textbf{#1}\enspace}

\newcommand{\rank}{\operatorname{rank}}
\newcommand{\cP}{\mathcal P}
\newcommand{\poly}{\operatorname{poly}}
\begin{document}
\raggedbottom
\lefthyphenmin=2\relax\righthyphenmin=3\relax
\clubpenalty=10000
\widowpenalty=10000
\displaywidowpenalty=10000
\thispagestyle{plain}
\begin{center}
{\LARGE\bfseries Memory and Sample Complexity of Learning Parities and Boolean Polynomials\par}
\vspace{9pt}
{\large Saman Farhat\qquad Farzad Didehvar\par}
\vspace{3pt}
{\small Amirkabir University of Technology, Tehran, Iran\par}
{\small \href{mailto:saman.farhat@aut.ac.ir}{\textsf{saman.farhat@aut.ac.ir}}\qquad \href{mailto:didehvar@aut.ac.ir}{\textsf{didehvar@aut.ac.ir}}\par}
\end{center}

\begin{abstract}
How many examples does a learner need with just enough memory to store the answer? We consider parities and multilinear polynomials modulo two on $n$ bits. The target and inputs are drawn independently and uniformly. Each label is flipped independently with probability $p<1/2$. The learner makes one pass, knows the sample index and computes freely, retaining only $b$ bits between examples. A parity sums an unknown subset of the input bits modulo two. Earlier work showed that learning parity with subquadratic memory requires exponentially many examples. We determine the leading exponent for $n\le b=o(n^2)$. For each fixed $0<\kappa<1$, we give an explicit $c(\kappa)>0$ such that recovery from $2^{\kappa n}$ examples is exponentially unlikely whenever $b\le cn^2$ for fixed $0\le c<c(\kappa)$. Yet with $n$ bits and $2^n$ examples, a learner that does not know $p$ succeeds with probability tending to one for each fixed $p$. For polynomials, the $D$ unknown coefficients correspond to all monomials of fixed degree $r\ge2$ and any prescribed lower-degree terms. For $D\le b=o(nD)$ and a known fixed bound $p\le p_0<1/2$, the minimum sample count for recovery with probability at least $2/3$ has base-two logarithm $n-\Theta_{r,p_0}(b^{1/(r+1)})$. To achieve this saving with just $D$ bits, the learner uses unfilled coefficient positions as working memory. With error-free labels, we ask how many times a learner can halve a candidate list while maintaining a fixed probability of including the target. In both problems we identify regimes where storing selected equations achieves the optimal number of halvings to leading order.
\end{abstract}
{\small\noindent\textbf{Keywords.}\enspace sample complexity, space complexity, parity learning, Boolean polynomials, branching programs, streaming algorithms.\par}
{\small\noindent\textbf{MSC 2020.}\enspace 68Q32, 68Q17, 68Q25.\par}

\section{Introduction}\label{sec:intro}
\subsection{Storing the graph while learning it}\label{sec:question}
Suppose we are trying to reconstruct an unknown graph on $n$ labeled vertices. Each observation gives us a uniformly random set of vertices and tells us whether the number of edges inside it is odd or even. We see the observations one at a time. Our notebook has one box for each possible edge, and each box holds one bit. Once we know the graph, we know what to write in every box. What should we write while we are still learning it?

Call an observation \emph{clean} if the answer is free of error. With clean observations we could wait for sets of size two. Start with all boxes empty, represented by zeros, and mark an edge whenever the corresponding pair is drawn and the answer is odd. If $j$ pairs remain unseen, the probability of seeing a new one on the next draw is $j/2^n$. The expected number of observations until we have seen every pair is therefore $2^n\sum_{j=1}^{\binom n2}1/j$. A fixed deadline several times this expectation gives constant success. We need never store the names of the pairs we have seen.

Larger sets can help even if we want to learn just one edge. Choose a group of $k$ vertices containing its endpoints and wait for observations contained in that group. Each draw qualifies with probability $2^{k-n}$. Each qualifying answer is a linear equation modulo two in the $\binom k2$ unknown edges of the group. We can store the equation using just the $k$ membership bits and the answer. In fact, $O(k^2)$ such equations suffice to recover all edges in the group with high probability. Indeed, any two distinct graphs give different answers on at least a quarter of the subsets, by the degree-two argument in Section~\ref{sec:subcube}. After $t$ qualifying draws the probability that any wrong graph still fits is at most $2^{\binom{k}{2}}(3/4)^t$.

The working record for this calculation takes $O(k^3)$ bits. A notebook with $\binom n2$ bits thus suggests groups of order $n^{2/3}$ and a saving of that order in the logarithm of the waiting time. There is a difficulty with repeating the calculation. Every edge we write down permanently takes a box away from the next group. Near the end we can no longer afford the calculation that made the first edge cheap.

For a uniformly random graph we show that a saving of order $n^{2/3}$ is attainable with exactly one bit per possible edge. We leave all edges incident to a single vertex of a smaller graph until last. These edges form a star, so an observation containing that vertex gives a parity equation in the remaining unknowns once we subtract the known edges. We use the still vacant boxes to finish the calculation. We also prove a matching bound on the order of the saving for \emph{every} way of encoding the observations in the notebook.

\subsection{From parity to graphs}\label{sec:related}
The unknown edges of the star give a simpler learning problem. For a hidden string of $d$ independent fair bits, an example consists of a uniformly random subset of the positions and the sum of the selected bits modulo two. This is the parity problem. We allow a public sample index, so the learner knows which observation it is reading. It can calculate freely during the update. Only the bits that remain available for the next update are charged.

Steinhardt, Valiant and Wager~\cite[Conjecture~1]{svw} asked how much memory is needed to learn parity from subexponentially many examples, that is, $2^{o(d)}$ examples. Raz~\cite[Theorems~1 and~2]{raz} proved that subquadratic memory forces exponentially many examples. The exponent still matters. For instance, can a learner with $d^2/\log d$ bits succeed from $2^{0.9d}$ examples? Our answer is no. Its probability of success is exponentially small. The same holds with $0.9$ replaced by any fixed positive constant below one. At $2^d$ examples, even $d$ bits suffice for success tending to one.

To see the cost of retaining all the evidence, take $d$ even. For each binary $(d/2)$-by-$(d/2)$ matrix $M$, consider the set of words $(Mv,v)$ as $v$ ranges over the binary strings of length $d/2$. These are solution sets of parity equations. Distinct matrices give distinct sets, so describing every such set exactly requires at least $d^2/4$ bits. A learner can discard equations and still hope to find the target. Our lower bound has to allow for this possibility.

In the graph problem, each equation includes every pair inside the observed set of vertices. The indicators of these pairs depend on one another, even when the hidden edge bits are independent. Montanaro and Shao~\cite[Section~1]{msgraph} consider the same parity of induced edges in a model that allows the learner to choose a query. Our subsets arrive independently and uniformly. Writing $x_i$ for membership of vertex $i$, we see that the contribution of edge $\{i,j\}$ is $x_i x_j$. This identifies the graph problem with learning a quadratic polynomial from random evaluations.

More generally, suppose all monomials of a fixed degree $r\ge2$ occur as possible terms, together with any specified collection of terms of smaller degree. Write $D$ for the number of unknown coefficients. For the full family of degree at most $r$, Beame, Oveis Gharan and Yang~\cite[Theorem~6(b)]{bgy} show that constant success requires $\Omega_r(nD)$ space or $2^{\Omega_r(n)}$ time. The same bound appears in their full report~\cite[Theorem~4.3(b)]{bgyfull}. Their model distinguishes identifying the target from predicting a new value~\cite[Section~2]{bgy}. Garg, Raz and Tal obtain the same orders of memory and samples from a general criterion for learning problems~\cite[Section~5.5, Corollary~7]{grt,grtfull}.

We ask how much of the exponent $n$ a particular intermediate budget saves. For $D\le b=o(nD)$ saved bits the answer is of order $b^{1/(r+1)}$, uniformly over the allowed choices of lower terms. This includes the smallest possible budget $b=D$. It continues to hold if labels are flipped independently at a rate bounded by a known constant below one half. For parity our construction at $2^d$ examples needs no advance bound on the rate and works for each fixed rate below one half.

\subsection{What can be learned before recovery?}
Return to the graph and suppose we have one bit per possible edge and $\ff{2^{0.9n}}$ clean examples. Our chance of naming the graph is exponentially small. How many graphs can we rule out? At any fixed probability of including the true graph, the best list is shorter than a list made without observations by a factor $2^{(5+o(1))n}$. Thus the learner can save about $5n$ bits in the description of the remaining uncertainty even though the graph itself takes $\binom n2$ bits.

For clean parity the transition between sample counts is particularly informative. Write $\Delta=d-\log_2 m$ for the shortfall in the exponent when we have $m$ examples. When $d\le b=o(d^2)$ and $\Delta/(db)^{1/3}$ tends to a fixed finite value greater than three, we bound the leading list gain from both sides. For example, with $b=d$ bits and $\Delta\sim4d^{2/3}$, storing equations saves about $0.25d^{1/3}$ bits in log list size. We show that no encoding can save more than $(0.2696+o(1))d^{1/3}$ bits. When $\Delta/(db)^{1/3}$ tends to infinity and the gain grows, we determine its leading term exactly.

\head{The proof idea.}
Many observation histories can lead to the same saved state. To follow what survives this loss of information, we run a second experiment in which every label is an independent fair bit. We measure the probability of reaching a state with the true target in a given set relative to the probability of reaching that state in the second experiment. When histories merge, these ratios average with known weights. Convexity at this step has precedents in Raz~\cite{raz17} and Garg, Raz and Tal~\cite[Claim~4.12]{grt}.

For polynomials the main difficulty is to control agreement on an arbitrary subset of inputs. For parity it is to control the accumulation of many small losses over a long stream. We examine the record at several time scales and choose the order of a moment according to the mass being estimated. The probability of a state and the mass it carries then enter the same bound. The final time can be treated separately, which is essential to our list estimate.

\head{Scope and guide to the proofs.}\label{sec:organization}
Related bounds quantify the dependence on label noise~\cite{gklr} and treat learning with errors over larger alphabets~\cite{ly}. In the multiple-pass model of Lyu et al.~\cite[Definitions~2--4]{ltwy} an example may be read again. Our estimates use a fresh observation at every update.

Section~\ref{sec:model} states the results. The probability calculation in Section~\ref{sec:idea} leads to the parity and polynomial bounds in Sections~\ref{sec:parity} and~\ref{sec:bias}. The list proof in Section~\ref{sec:lists} also uses the interval estimate of Appendix~\ref{sec:likelihood}. The constructions in Section~\ref{sec:upper} can be read directly after the statements. Section~\ref{sec:scales} compares the memory requirements at a given sample count. Appendices~\ref{sec:comparison} and~\ref{sec:checkpoint-limit} distinguish the limits of particular estimates from the open question about arbitrary learners.
\section{The learning problem and the results}\label{sec:model}
\subsection{Observations and memory}
We measure the information a learner can carry from one example to the next. To separate this question from the cost of computation, we let the learner perform arbitrary calculations while it has access to the current example.

All arithmetic on bits is in the field $\FF=\{0,1\}$, so addition is modulo two. We write $[n]=\{1,\ldots,n\}$, $\log=\log_2$ and $\ln$ for the natural logarithm. Our asymptotic statements concern sequences of problems with input dimension tending to infinity. A subscript on $O,\Omega$ or $\Theta$ indicates which parameters may affect the constants.

\begin{defn}[One example per update]\label{def:onerow}
A target $\theta$ is chosen uniformly from a known set $\mathcal T$ of $N=2^D$ possibilities. Each target specifies a function $f_\theta:\FF^n\to\FF$. The learner sees $m$ examples in order. An example is a pair
\[
              (x,y),\qquad y=f_\theta(x)+e.
\]
The inputs are independent uniform vectors in $\FF^n$. The errors are independent bits with $\Pr(e=1)=p$, where $0\le p<1/2$. Inputs, errors and target are mutually independent. We call the data \emph{clean} if $p=0$. Exact recovery means that the final guess equals $\theta$.
\end{defn}

After using an example the learner loses access to it. We call the information that remains its \emph{saved state}. The sample index is public. At step $i$ the learner knows $i$ and can follow a schedule chosen independently of the data and target. It can also read an independent random tape. We count neither the schedule nor the tape against the memory budget. Success is averaged over these choices, the target and the examples. Fixing the schedule and tape leaves a deterministic procedure, which we can describe by a graph.

\begin{defn}[Program, width and merge]\label{def:bp}
A \emph{layered branching program} starts at one vertex at time zero. For each $i=1,\ldots,m$ its $i$th layer has a vertex for each possible saved state after $i$ examples. At each vertex before the last layer, every possible example specifies one outgoing edge to the next layer. Two histories \emph{merge} if they reach the same vertex. From then on, identical future examples give identical answers on the two histories. The \emph{width} is the largest number of vertices in any layer. A \emph{decoder} assigns an answer to each final vertex.
\end{defn}

\begin{defn}[Memory budget]\label{def:budget}
A learner uses $b$ bits if its width is at most $2^b$ for every fixed tape and schedule. Here $b$ is a nonnegative integer. We count all data-dependent information, including addresses, the control state and anything the decoder can read. A learner may finish early if it retains its answer until the common final layer. Any readable indication of when it finished counts toward the budget.
\end{defn}

For example, the index can tell the learner which of a predetermined sequence of trials to run. To count the trials that succeeded, the learner has to save a counter. Conversely, if the width is at most $2^b$, we can number the vertices separately in each layer and store just the current number in $b$ bits.

There is an immediate constraint on the final answer. For fixed tape and schedule, at most $2^b$ distinct answers occur at the last layer. The uniform target must belong to this set for the learner to succeed. Averaging over the tape and schedule gives
\begin{equation}\label{eq:readout}
              \Pr(\widehat\theta=\theta)\le 2^{b-D}.
\end{equation}
Write $m^*$ for the least number of examples at which some learner with the prescribed budget recovers the target with probability at least $2/3$. Its arguments specify the family and error rate when needed. Since the budget is an integer, \eqref{eq:readout} gives $m^*=\infty$ for $b<D$.

The transition rules can depend on the input dimension and the length of the stream. We impose no limit on their description length, on running time or on temporary space discarded within an update. Some constructions exploit this freedom to search a finite set of polynomials exhaustively.

\subsection{Two ways to sample a linear equation}\label{sec:main-result}
In each family the clean label is a linear equation in the unknown bits. We call the vector of their multipliers the \emph{row} of the equation. What changes from one family to another is the law of this row.

\head{Parity.}
Here $D=n$. When discussing parity alone we write $d=n$, denote the target by $X$ and write $a$ for the input. The label before any error is $a\cdot X=\sum_{i=1}^d a_iX_i$. The input itself is the row, so all $2^d$ rows are equally likely.

\head{A graph.}
Let $\theta$ specify a simple graph with vertex set $[n]$. Each of the $D=\binom n2$ possible edges has an independent fair indicator $a_{\{i,j\}}$. An input selects $U=\{i:x_i=1\}$. The clean label is
\[
             \sum_{\{i,j\}\subseteq U} a_{\{i,j\}}
             \;=\;\sum_{i<j}a_{\{i,j\}}x_i x_j .
\]
Thus the clean label gives the parity of the number of edges induced by $U$. Each possible edge contributes a coordinate to the row. That coordinate is one exactly when both endpoints belong to $U$. On three vertices, for example, a row that includes $\{1,2\}$ and $\{2,3\}$ must include $\{1,3\}$. This dependence among the entries of the row is present even though the edge indicators of the unknown graph are independent.

\head{Polynomials.}
Fix $r\ge2$ independently of $n$. A known collection $\mathcal I$ of subsets of $[n]$ contains every $r$-set and any choice of sets of size less than $r$, with no larger sets. Let $D=|\mathcal I|$. Each $T\in\mathcal I$ has an independent fair coefficient $a_T$. We write $P$ for the target and $D_j(v)$ for the number of possible monomials of degree at most $j$ in $v$ variables, including the constant. Thus
\[
 P(x)=\sum_{T\in\mathcal I}a_T\prod_{i\in T}x_i,\qquad
 D_j(v)=\sum_{i=0}^j\binom vi .
\]
Each variable occurs at most once in a monomial. This is the multilinear representation, which suffices because $x_i^2=x_i$ on the binary cube. The empty product is one. Write $\cP_j(v)$ for the full family with all $D_j(v)$ coefficients allowed. To see uniqueness, evaluate a polynomial at the indicator of a set $T$. The value is the sum of the coefficients indexed by subsets of $T$. Processing sets in order of increasing size recovers the coefficient of $T$ once those of all its proper subsets are known.

When $\mathcal I$ consists of the $r$-sets alone, the coefficients specify an $r$-uniform hypergraph, that is, a collection of edges of size $r$. The label gives the parity of the number of edges contained in $U$. The graph experiment takes $r=2$. In all these polynomial experiments at most $2^n$ of the $2^D$ possible rows can occur. To analyze them we will need to know how their coordinates depend on one another.

\subsection{Exact recovery}
For parity we first ask what happens at a fixed fraction $\kappa$ of the exponent $d$ in $2^d$. We give an explicit memory coefficient. The integer $H$ counts the time scales at which the proof examines the saved state. We may choose $H$ after fixing $\kappa$, independently of the learner.

\begin{thm}[Sample exponent]\label{thm:main}
For each fixed $0<\kappa<1$, put
\[
 c(\kappa)=\max_{H\in\mathbb N,\ H\ge1}
 \frac{[1-\kappa-\kappa/H]_+^2}{4H+2},
 \qquad [v]_+=\max(v,0).
\]
\begin{enumerate}
\item[(a)] \emph{(Lower bound.)} For every fixed $0\le c<c(\kappa)$ there are $\alpha>0$ and $d_0$, depending only on $\kappa$ and $c$, such that for $d\ge d_0$ every learner in the parity model with $b\le cd^2$ and at most $\ff{2^{\kappa d}}$ examples has $\Pr(\widehat X=X)\le 2^{-\alpha d}$. This holds for clean examples and for all the independent flip rates $0\le p<1/2$.
\item[(b)] \emph{(Upper bound.)} One family of learners, using $d$ bits and $2^d$ examples with a public sample index, succeeds with probability $1-o(1)$ as $d\to\infty$, for each fixed $0\le p<1/2$ and without knowing $p$.
\item[(c)] \emph{(Readout.)} At any length, success probability at least $2/3$ requires at least $d$ saved bits.
\end{enumerate}
\end{thm}

For $H>\kappa/(1-\kappa)$ the numerator is positive. Thus every budget $b=o(d^2)$ eventually falls below a positive multiple of $d^2$ allowed in (a). The estimate in (a) is uniform in the flip rate. In (b) the same learner works for each fixed $p$, but the convergence need not be uniform as $p$ approaches $1/2$. Consequently, for each fixed $p<1/2$ and $d\le b=o(d^2)$,
\begin{equation}\label{eq:mstar}
                 \log m^*(d,b)=d-o(d).
\end{equation}
Indeed, the ratio $\log m^*/d$ eventually exceeds each fixed $\kappa<1$ and is at most one. For example, $c(1/2)=1/126$. A second question arises when $\log m$ approaches $d$. Put $R=(db)^{1/3}$. For $d\le b=o(d^2)$ we show in Corollary~\ref{cor:move} that even $2^{d-(3+\eps)R}$ examples give success at most $2^{-\Omega_\eps(R)}$ for every fixed $\eps>0$. Section~\ref{sec:scales} explains the resulting memory bound and the gap that remains.

For higher degrees we can determine the order of the saving $n-\log m^*$. Here we supply the learner with a fixed upper bound $p_0<1/2$ on the flip rate. The construction uses the same schedule for every $p\in[0,p_0]$.

\begin{thm}[Fixed degree]\label{thm:fixed-degree}
For fixed $r\ge2$, every sequence $D\le b=o(nD)$, and every actual flip rate $0\le p\le p_0$, there are constants $0<c<C$ depending only on $r,p_0$ such that, for all sufficiently large $n$,
\[
 n-C b^{1/(r+1)}\ \le\ \log m^*(n,\mathcal I,b,p)
 \le\ n-c b^{1/(r+1)} .
\]
The upper-bound learner may use the supplied bound $p_0$, but does not know the actual rate $p$. With fewer than $D$ whole bits the success probability is at most $1/2$ at every sample count, by~\eqref{eq:readout}.
\end{thm}

\begin{cor}[A graph with one bit per possible edge]\label{cor:graph}
If $b=D=\binom n2$ in the graph experiment, then
\[
                       \log m^*=n-\Theta_{p_0}(n^{2/3}).
\]
\end{cor}
\begin{proof}
Take $r=2$ and only the pairs in $\mathcal I$. Then $b=o(nD)$ and $b^{1/3}=\Theta(n^{2/3})$.
\end{proof}

The difficulty at $b=D$ is that the completed answer fills the record. A learner with $2D$ bits could keep a separate $D$-bit working area. With only $D$ bits the learner has to give up that area as it writes the answer.

\subsection{Partial recovery}\label{sec:partial}
Consider two clean equations $X_1+X_2=1$ and $X_2+X_3=0$. They leave the two possibilities $100$ and $011$. Every individual bit remains undetermined, yet the candidate set has shrunk by a factor of four. We use this reduction in size to measure progress.

A \emph{list decoder} assigns a set of at most $K$ targets to each final state. The list may be implicit. For example, a state can describe a system of equations and its list can consist of all solutions. Only the state used to specify the list counts toward the budget. Fix $0<\pi<1$ and let $K^*_\pi$ be the least possible maximum list size with probability at least $\pi$ of containing the target. Ignoring the data requires $\cc{\pi 2^D}$ candidates. For $1\le m<2^n$ put
\[
 G_\pi=\log\frac{\cc{\pi2^D}}{K^*_\pi},\qquad
 \Delta=n-\log m,\qquad S=\min\{m,b/\Delta\}.
\]
We call $\pi$ the required \emph{coverage}, $\Delta$ the \emph{sample deficit} and $G_\pi$ the \emph{list gain}. Saving one bit of log list size means halving the number of candidates at the same coverage. There are two reasons to expect the scale $S$. The $m$ labels supply at most $m$ bits. Also, by waiting for rows supported on a prescribed set of about $\Delta$ coordinates, the learner can store roughly $b/\Delta$ equations. The upper bound on the gain must apply to any saved state, including one that stores no recognizable equations.

\begin{thm}[How far a list can shrink]\label{th:list}
Assume clean observations, $b\ge D$ and $S\to\infty$. Suppose either
\begin{itemize}
\item the target is a parity and $nb=o(\Delta^3)$, or
\item the target is a polynomial of fixed degree $r\ge2$ as above and $b=o(\Delta^{r+1})$.
\end{itemize}
Then $G_\pi=(1+o(1))S$. For each fixed $\xi>0$, any list of size at most $2^{D-(1+\xi)S}$ has coverage at most $2^{-\Omega_\xi(S)}$. A list of size at most $2^{D-(1-o(1))S}$ achieves coverage tending to one.
\end{thm}

\begin{cor}[A constant number of equations]\label{cor:steps}
For clean parity let $b/n\to c$ for a fixed finite $c\ge1$ and $m=\ff{2^{\kappa n}}$ with $0<\kappa<1$. If $c/(1-\kappa)$ is not an integer, put $t=\ff{c/(1-\kappa)}$. Then
\[
                        K^*_\pi=(\pi+o(1))2^{n-t}.
\]
\end{cor}
At $b=n$ and coverage $2/3$, the limiting fraction of the cube in the best list is $1/3$ at $\kappa=0.49$ and $1/6$ at $\kappa=0.51$. The integer boundary $\kappa=0.50$ needs separate care. Section~\ref{sec:lists} gives the bounds there.

\head{The graph example revisited.}
At $b=\binom n2$ and $m=\ff{2^{0.9n}}$ we have $\Delta=(0.1+o(1))n$. Theorem~\ref{th:list} therefore gives a gain of $(5+o(1))n$ bits. The logarithm of the list size is still quadratic in $n$, and Theorem~\ref{th:failure} bounds exact success by $2^{-\Omega(n^2)}$.

\head{When the parity deficit is comparable to $(db)^{1/3}$.}
Return to parity and write $d=n$, $\Delta=d-\log m$, $R=(db)^{1/3}$ and $q=b/R$. Theorem~\ref{th:list} assumes $\Delta/R\to\infty$ for parity. At a fixed ratio the same storage strategy still works. We can bound how much any other strategy gains over it.

\begin{thm}[List gain at a fixed ratio]\label{th:ratio}
Assume clean parity examples, $d\le b=o(d^2)$ and $\Delta/R\to\lambda$ for some fixed $3<\lambda<\infty$. Let $x$ be the unique solution in $(0,1)$ of $x+2/\sqrt{x}=\lambda$. For every fixed $0<\pi<1$,
\begin{equation}\label{eq:list-ratio}
 \frac1\lambda\ \le\ \liminf\frac{G_\pi}{q}
 \ \le\ \limsup\frac{G_\pi}{q}\ \le\ \frac1{\lambda-x}.
\end{equation}
\end{thm}
The function $z+2/\sqrt z$ decreases from infinity to $3$ on $(0,1]$. The ratio of the two outer bounds is $1+x^{3/2}/2<3/2$. For instance, take $b=d$ and $\Delta\sim4d^{2/3}$. The lower coefficient of $d^{1/3}$ is $0.25$ and the upper coefficient is about $0.2696$. The exact coefficient remains open. When $\Delta/R\to3$ and $\Delta\ge3R$ eventually, Appendix~\ref{sec:checkpoint-limit} gives lower and upper coefficients $1/3$ and $1/2$ for $G_\pi/q$. The one-sided condition matters in that argument.

\begin{table}[!ht]
\centering
\small
\begin{tabularx}{\linewidth}{@{}l>{\raggedright\arraybackslash}X>{\raggedright\arraybackslash}X@{}}
\toprule
Task & Memory regime & Main conclusion \\
\midrule
Parity, exact recovery & $d\le b=o(d^2)$ & $\log m^*=d-o(d)$. For $\Delta\ge(3+\eps)R$, success is at most $2^{-\Omega_\eps(R)}$. \\
Degree-$r$ polynomial, exact recovery & $D\le b=o(nD)$ & $\log m^*=n-\Theta_{r,p_0}(b^{1/(r+1)})$. \\
Uniform graph, exact recovery & $b=\binom n2$ & $\log m^*=n-\Theta_{p_0}(n^{2/3})$. \\
Clean data, list recovery & Theorem~\ref{th:list} & The leading term of $G_\pi$ is $\min\{m,b/(n-\log m)\}$. \\
Clean parity, list recovery & Theorem~\ref{th:ratio} & If $\Delta/R\to\lambda\in(3,\infty)$, the bounds on $G_\pi/q$ differ by a factor less than $3/2$. \\
\bottomrule
\end{tabularx}
\caption{Exact recovery and list size at fixed coverage. Here $R=(db)^{1/3}$ and $q=b/R$ for parity. The exact recovery statements use fixed noise rates below $1/2$. For polynomials, including graphs, the learner knows an upper bound $p_0<1/2$.}
\label{tab:main-results}
\end{table}

\section{Following a set of possible answers}\label{sec:idea}
Fix a target family from Definition~\ref{def:onerow}. If the learner kept every equation, we could follow the set of solutions as it shrinks. A saved state may combine histories with quite different solution sets. Instead we fix a set $E$ of targets and follow the probability that the true target belongs to $E$ and the learner reaches a given state. We will need this calculation for many choices of $E$, one at a time.

\subsection{The reference experiment}\label{sec:merge}
Fix the tape and the schedule. Keep the inputs unchanged in law and replace the labels by independent fair bits. This defines the \emph{reference experiment}. Write $R(o)=2^{-n-1}$ for the reference probability of one observation $o=(x,y)$. Given $\theta$, the ratio of its true probability to $R(o)$ is
\[
       L_\theta(o)=1+(1-2p)(-1)^{y+f_\theta(x)} .
\]
Indeed, the ratio is $2(1-p)$ on agreement and $2p$ otherwise. It has reference mean one and lies in $[0,2]$.

Write $\rho_v$ for the reference probability of reaching vertex $v$. We can ignore vertices with $\rho_v=0$ because every observation has positive reference probability. In the true experiment we sometimes stop counting a pair consisting of a target and a path. We call the pairs still counted \emph{live}. Removing a pair affects only our accounting. The program and the reference experiment continue unchanged.

We measure the true joint mass at $v$ in units of $\rho_v$. On arrival, the entry for target $\theta$ is
\[
 r_v(\theta)=\frac{\Pr_{\rm true}(\theta\text{ is the target and the path arrives live at }v)}{\rho_v}.
\]
Set the entries we remove at $v$ to zero and call the resulting array $q_v$. At the start every entry of both arrays equals $1/N$. For $E\subseteq\mathcal T$ write $r_v(E)$ and $q_v(E)$ for the sums of the corresponding entries. For example, removing all entries in $E$ at $v$ costs $\rho_v r_v(E)$ in true probability. The total live probability on arrival at a layer is $\sum_v\rho_v r_v(\mathcal T)$. An individual sum $r_v(\mathcal T)$ can exceed one.

Suppose we keep all final entries below or equal to $F/N$. A list of size at most $K$ at each vertex then covers live probability at most $\sum_v\rho_v KF/N=KF/N$. To bound overall coverage, it remains to bound the probability removed along the way.

For a transition from $v$ to $z$ on $o$, write $(v,o)\to z$. Conditional on the target, the next observation is independent of past deletions. Consequently
\begin{equation}\label{eq:merge}
 r_z(\theta)=\sum_{(v,o)\to z}
             \frac{\rho_vR(o)}{\rho_z}\,q_v(\theta)L_\theta(o).
\end{equation}
The incoming weights sum to one since $\rho_z=\sum_{(v,o)\to z}\rho_v R(o)$. This identity includes incoming edges on which we have removed all true mass. Sum over $\theta\in E$ and apply Jensen's inequality to any convex function $\psi$ on the nonnegative reals. After averaging over the next layer we obtain
\begin{equation}\label{eq:jensen}
 \sum_z\rho_z\psi(r_z(E))\le
 \sum_v\rho_v\E_{o\sim R}\psi\left(\sum_{\theta\in E}q_v(\theta)L_\theta(o)\right).
\end{equation}
The factor $\rho_z$ cancels the denominator of each incoming weight. Every pair $(v,o)$ then appears once. This is the step that lets us handle an arbitrary number of histories at a vertex.

\begin{example}[A merge with two incoming edges]\label{ex:merge}
Take $d=1$ and two fresh clean parity examples. Write $Y$ for the observed label and $x$ for a possible value of the target bit. In the first step the program moves to $u$ if the example is $(a,Y)=(1,0)$ and to $v$ otherwise. Under the reference law the four possible examples are equiprobable, so $\rho_u=1/4$ and $\rho_v=3/4$. Under the real law the example is $(1,0)$ exactly when $a=1$ and $X=0$, so the joint masses of the target and the state at $u$ and $v$, in the target order $0,1$, are $(1/4,0)$ and $(1/4,1/2)$. Without deletions this gives
\[
 r_u=q_u=(1,0),\qquad r_v=q_v=(1/3,2/3).
\]
In the second step exactly two edges lead to $z$, one from each parent, and all other edges lead to a different state. The two reference edge masses sum to $\rho_z=1/4$. The columns below are the parent, the second example, its reference mass, its weight in \eqref{eq:merge}, and the array $q_w(x)L_x(o)$ in the target order $0,1$.
\begin{center}
\begin{tabular}{@{}ccccc@{}}
\toprule
Parent $w$ & Second example $o$ & $\rho_w R(o)$ & Weight in \eqref{eq:merge} & $(q_w(x)L_x(o))_{x=0,1}$ \\
\midrule
$u$ & $(0,0)$ & $1/16$ & $1/4$ & $(2,0)$ \\
$v$ & $(1,1)$ & $3/16$ & $3/4$ & $(0,4/3)$ \\
\bottomrule
\end{tabular}
\end{center}
For the example $(0,0)$ both targets have likelihood two. For $(1,1)$ only the second target does. Hence
\[
 r_z=\tfrac14(2,0)+\tfrac34(0,4/3)=(1/2,1).
\]
The sum $3/2$ tells us that $z$ is reached $3/2$ times as often in the true experiment as in the reference experiment. Its true probability is $3/8$. To obtain the posterior probability of $X=1$ given $z$, divide the second entry by the sum, giving $2/3$. For the convexity estimate we keep the original entries. For instance, with $\psi(x)=x^2$,
\[
 r_z(\{1\})^2=1\le \tfrac14\,0^2+\tfrac34(4/3)^2=4/3.
\]
Finally, delete all real mass at $u$ after the first step. The first vector in the average becomes zero, while both reference weights stay fixed. Now $r_z=(0,1)$ and the real probability of arriving live at $z$ is $1/4$. This is why the analysis can keep the same reference program through every deletion.
\end{example}

\subsection{Fluctuation in one update}\label{sec:variance}
How much can the mass of $E$ change before the next merge? At a fixed parent $v$, put $M=q_v(E)$ and $Z=\sum_{\theta\in E}q_v(\theta)L_\theta(o)$ for $o$ drawn under the reference law. Then $0\le Z\le2M$ and $\E_R Z=M$. If $M=0$, the mass stays zero on every outgoing edge. Otherwise the weights on $E$ give a distribution $\mu(\theta)=q_v(\theta)\ind_E(\theta)/M$, where $\ind_E$ is the indicator of $E$. Define its \emph{bias} at input $x$ by
\[
             g_\mu(x)=\E_{\theta\sim\mu}(-1)^{f_\theta(x)}.
\]
It is the difference between the probabilities of labels zero and one before the error. Since $Z-M=M(1-2p)(-1)^y g_\mu(x)$, we have
\begin{equation}\label{eq:variance}
              \operatorname{Var}_R Z\le M^2\E_x g_\mu(x)^2 .
\end{equation}
We seek a nondecreasing upper bound $\nu(h)$ on this mean square whenever every individual target has probability at most $2^h/N$ under $\mu$. If each parent entry is at most $T/N$, then $\mu(\theta)\le T/(NM)$ and we can use $h=\log(T/M)\ge0$.

For parity the functions $a\mapsto(-1)^{a\cdot X}$ are orthogonal under uniform averaging. Two distinct strings differ at some coordinate, and toggling that input bit reverses the sign of the product. Expanding the square therefore gives
\[
          \E_a g_\mu(a)^2=\sum_X\mu(X)^2\le\max_X\mu(X).
\]
Hence we can take $\nu(h)=2^{h-n}$ and, more directly, $\operatorname{Var}_R Z\le TM/N$. We will derive the polynomial analogue in Section~\ref{sec:bias}.

\subsection{Why several thresholds help}
To see the role of intermediate values, suppose $E$ has mass less than $1/8$ at every starting state. Two updates cannot bring its mass to $1/2$. Each update at most doubles the mass before a merge, and averaging preserves an upper bound. Over longer intervals we need to estimate the chance of a succession of increases.

For a threshold $a$ we follow the squared excess $(x-a)_+^2$, where $z_+=\max(z,0)$. This function is convex, so it satisfies~\eqref{eq:jensen}. It vanishes when $x\le a$. In particular, parents of mass at most $a/2$ make no contribution on the next step. By spacing consecutive thresholds a little more than a factor of two apart, we can bound the increase in one squared excess by the preceding excess.

\begin{lem}[Successive thresholds]\label{lem:steps}
Consider an interval of $l$ updates, a terminal vertex $v$ and a fixed set $E$ with $\beta=r_v(E)>0$. For $0<\eta<1/2$ and an integer $u\ge1$ put
\[
 \lambda=2+\eta,\qquad a_i=(1-\eta)\beta\lambda^{i-u}\quad(1\le i\le u),
 \qquad F=\frac{\lambda^{u-1}}{1-\eta}.
\]
Assume every starting state has $q_z(E)\le\beta/F=a_1$. At update $j$ suppose that for every parent with $M>a_i/2$ the conditional variance in~\eqref{eq:variance} is at most $v_{ij}M^2$, where $v_{ij}$ are deterministic nonnegative bounds. Set $V_i=\sum_{j=1}^l v_{ij}$. If $V_1\le1$, then
\begin{equation}\label{eq:steps}
             \rho_v\le 2\mathrm e^2(\lambda/\eta)^{2u}\prod_{i=1}^u V_i .
\end{equation}
\end{lem}

\begin{proof}
Write $\psi_i(x)=(x-a_i)_+^2$ and let $A_i(j)$ be the reference average of $\psi_i$ of the arriving mass of $E$ after $j$ steps of the interval. Use the retained masses at the initial time. They are at most $a_1$, so $A_i(0)=0$ for every $i$. We first estimate the change at one parent. Since $\psi_i'(x)=2(x-a_i)_+$ changes by at most twice the change in $x$, integration gives
\[
 \psi_i(Z)\le\psi_i(M)+2(M-a_i)_+(Z-M)+(Z-M)^2.
\]
The middle term averages to zero. On $M\le a_i/2$ we instead use $\psi_i(Z)=0$. For $i>1$ and $M>a_i/2$,
\[
      M-a_{i-1}=M-a_i/\lambda\ge(\eta/\lambda)M.
\]
Thus the variance contribution is at most $(\lambda/\eta)^2v_{ij}\psi_{i-1}(M)$. For $i=1$ use $M^2\le2\psi_1(M)+2a_1^2$. By~\eqref{eq:jensen} and monotonicity of $\psi_i$ under deletion,
\begin{align*}
 A_1(j)&\le(1+2v_{1j})A_1(j-1)+2v_{1j}a_1^2,\\
 A_i(j)&\le A_i(j-1)+(\lambda/\eta)^2v_{ij} A_{i-1}(j-1)\quad(i>1).
\end{align*}
Add $a_1^2$ to both sides of the first recurrence and iterate. Since $1+y\le\exp y$, we obtain $\max_j A_1(j)\le a_1^2(\exp(2V_1)-1)\le2a_1^2 V_1\exp(2V_1)$. Summing the second recurrence from the start to any time bounds $\max_j A_i(j)$ by $(\lambda/\eta)^2V_i\max_j A_{i-1}(j)$. At the terminal vertex the excess over $a_u$ equals $\eta\beta$, so $A_u(l)\ge\rho_v(\eta\beta)^2$. Divide by $(\eta\beta)^2$ and use $a_1\le\beta$, $V_1\le1$ and $\lambda\ge1$.
\end{proof}

We will often choose $E$ to be the set removed at one particular terminal vertex. To justify this order of choices, fix the program and the observation laws first. The arrays and removal sets are then deterministic. Apply the lemma to that same $E$ on every continuation, including those ending elsewhere. Conditioning the observations on reaching the terminal vertex would change their law.

\subsection{Choosing the intervals}\label{sec:grids}
We call a common upper bound on the retained entries at a time a \emph{cap}. A low final cap limits the coverage of the decoder. To keep the probability lost to earlier caps small, we use a few widely spaced times with tight caps and allow larger entries between them. We call these times \emph{checkpoints}. They organize the proof and require no extra memory from the learner.

Take integers $H,B\ge1$ with $B^H\ge m\ge1$. For $0\le i\le H$ let $G_i$ be a set of times, called a grid. Start with $G_0=\{0\}$ and end with $G_H=\{0,\ldots,m\}$. At intermediate levels put
\[
 G_i=\{0\}\cup\{\cc{km/B^i}:1\le k\le B^i\}.
\]
The grids are nested because $B$ is an integer. Assign each positive time to the first grid containing it and call that grid's index its \emph{level}. At most $B^i$ times have level $i$, and $m$ has level one. For example, take $m=8$, $B=2$ and $H=3$. The times of level one are $4,8$, those of level two are $2,6$, and the odd times have level three.

For a test at time $t$ of level $i$, start just after trimming at the last strictly earlier time in $G_{i-1}$. The interval length is at most $m/B^{i-1}$. Indeed, a longer interval for $i>1$ would include the first crossing of another multiple of $m/B^{i-1}$, either before $t$ or at $t$ itself. Both contradict the choice of interval. For $i=1$ we start at zero.

At level $i$ use $u_i$ thresholds. Let $F_i=\lambda^{u_i-1}/(1-\eta)$ as in Lemma~\ref{lem:steps}. Starting with $T_0=1$, put $T_i=T_{i-1}F_i$ and $T=T_H$. At each time of level $i$ remove precisely the entries above $T_i/N$. If these entries form the set $E$ at vertex $v$ and have mass $\beta=r_v(E)>0$, then $|E|\le N\beta/T_i$. Each entry at the chosen starting time is at most $T_{i-1}/N$. Consequently $E$ has starting mass at most $\beta/F_i$ at every vertex, as required by the lemma.

Fix $0<\eps<1$. Call a vertex at level $i$ exceptional if $\beta>\delta_i=\eps/(HB^i)$. At one test the true loss from all other vertices is at most $\delta_i$ because the reference weights sum to one. This costs at most $\eps$ across all levels. Each exceptional vertex costs at most $2T\rho_v$, since the preceding total is at most $T$ and a likelihood is at most two. The final cap is $F_1/N$ since $m$ has level one. Combining the surviving and deleted contributions gives
\begin{equation}\label{eq:charge}
 \Pr(\theta\text{ in list})\le \eps+\frac{KF_1}{N}
                   +2T\sum_{v\,\mathrm{exceptional}}\rho_v .
\end{equation}

\section{Why parity needs the full leading exponent}\label{sec:parity}
We first keep the number of levels fixed. The choice of $H$ balances two costs. More levels shorten the intervals in each test, but also increase the largest cap $T/N$ used to control the variance. To see the coefficient $c(\kappa)$ we must keep track of the different variance bounds at the individual thresholds.
\begin{proof}[Proof of Theorem~\ref{thm:main}(a) and (c)]
Part (c) follows from~\eqref{eq:readout}. With no examples, success is $2^{-d}$. Suppose $m\ge1$ and fix $H$ with $1-\kappa-\kappa/H>0$. Choose $B=\cc{m^{1/H}}$, $\eta=1/d$ and $\eps=2^{-\xi d}$ for a small fixed $\xi>0$. At every level use the same number $u$ of thresholds. Thus $F_i=F$ and $T=F^H$. Define
\[
 A=d-\log m-\log B-\log(H/\eps),\qquad u=\ff{A/(2H+1)} .
\]
We have $A\ge (1-\kappa-\kappa/H-\xi)d-O_H(1)$, positive and linear in $d$ for the chosen $\xi$. In particular $u\ge1$ for large $d$.

Consider an exceptional vertex at level $\ell$. Index the thresholds within its test by $i$. The parity variance bound $TM/N$ allows $v_{ij}=2T/(Na_i)$ whenever $M>a_i/2$. By the interval length and the definition of exceptional,
\[
 V_i\le \frac{m}{B^{\ell-1}}\,\frac{2T}{Na_i}
 \le \frac{2\lambda^{u-i}}{1-\eta}\,\frac{TmHB}{N\eps}.
\]
The factor $B^{\ell-1}$ saved by shortening the interval cancels all but one factor of $B$ in $1/\delta_\ell$. Since $\log\lambda=1+O(1/d)$, we have $\log T=Hu+O_H(1)$. In particular $\log V_1\le -A+(H+1)u+O_H(1)<0$ for large $d$. This verifies the remaining hypothesis of Lemma~\ref{lem:steps}. In the product of the $V_i$ the factors $\lambda^{u-i}$ contribute $\lambda^{u(u-1)/2}$. Taking logarithms in~\eqref{eq:steps} gives
\begin{align*}
 -\log \rho_v
 &\ge u A-u\log T-\tfrac{u(u-1)}2\log\lambda-O(u\log d)\\
 &\ge u A-(H+\tfrac12)u^2-O_H(d\log d)\\
 &\ge A^2/(4H+2)-O_H(d\log d).
\end{align*}
The last line follows by completing the square at $A/(2H+1)$ and rounding down by less than one.

The maximum defining $c(\kappa)$ is attained since the expression is positive for some $H$ and tends to zero as $H$ grows. Take a maximizing $H$. For $c<c(\kappa)$ choose $\xi>0$ small enough that $(1-\kappa-\kappa/H-\xi)^2/(4H+2)>c$ with positive numerator before squaring. Then $-\log\rho_v\ge b+\Omega(d^2)$. There are at most $m2^b$ tested vertices and $\log T=O_H(d)$. The last term of~\eqref{eq:charge} is therefore $2^{-\Omega(d^2)}$. For $K=1$, the middle term is exponentially small since $\log F\le d/(2H+1)+O(1)$. The first term is $2^{-\xi d}$. The bounds are independent of the fixed tape and schedule, so averaging proves (a).
\end{proof}

\head{An example at the half exponent.}
For $m=\ff{2^{d/2}}$, taking $H=1$ would spend essentially all of $d$ on $\log m+\log B$. With $H=3$ their sum is $2d/3+o(1)$ and $A=(1/3-\xi)d+O(1)$. The coefficient from the square above approaches $(1/3)^2/14=1/126$ as $\xi$ decreases to zero.

\head{The maximizing level.}
Extend the expression defining $c(\kappa)$ to real $H>\kappa/(1-\kappa)$. Its derivative has the sign of
\[
 -(1-\kappa)H^2+3\kappa H+\kappa .
\]
Thus it suffices to check the positive integers on either side of the positive root, or just $1$ when the root is below $1$. For $\kappa=1/2$ the two values at $H=3,4$ are $1/126$ and $1/128$. For $\kappa=0.9$ the candidates $H=27,28$ give $1/24750$ and $19/470400$. In both cases the smaller level count wins.

When $\log m=o(d)$, the same proof with $H=1$ gives the lower coefficient $1/6$ at fixed positive success. Indeed $\log m+\log B=o(d)$ and we can take $\xi$ arbitrarily small. The conjecture of Steinhardt, Valiant and Wager~\cite[Conjecture~1]{svw} asks for $1/4$. The coefficient question for subexponentially many samples is distinct from the question of how close $\log m$ can get to $d$ with $o(d^2)$ bits.

\begin{cor}[Lists and prediction]
Fix $0<\kappa<1$ and $0<\eta<1$. In the parity model with $b=o(d^2)$ and $m\le\ff{2^{\kappa d}}$, suppose that each final state outputs a list of at most $2^{(1-\eta)d}$ strings. The probability that the list contains $X$ is at most $2^{-\Omega_{\kappa,\eta}(d)}$.

Alternatively, let the final state specify a predictor $h:\FF^d\to\FF$ for the clean label of an independent uniform test row. Write $\operatorname{acc}(h,x)=\Pr_a[h(a)=a\cdot x]$. For every fixed $0<\delta<1/2$,
\[
 \Pr\!\left[\operatorname{acc}(h,X)\ge\tfrac12+2^{-\delta d}\right]
 \le 2^{-\Omega_{\kappa,\delta}(d)}.
\]
The outer probability is over the training experiment and the learner's coins.
\end{cor}
\begin{proof}
For a list choose $H$ so large that $1-\kappa-\kappa/H>0$ and $1/(2H+1)<\eta/2$, using here $\eta$ for the fixed list parameter. Use $1/d$ for the spacing parameter in Lemma~\ref{lem:steps}. Since $b=o(d^2)$ the preceding proof still makes the exceptional loss exponentially small. Now $KF_1/N\le2^{-\eta d/2+O(1)}$. If $m=0$, coverage is at most $K/N$.

Fix $h$ and write $u(a)=(-1)^{h(a)}$. Its correlation with parity $x$ is $\widehat u(x)=2^{-d}\sum_a u(a)(-1)^{a\cdot x}=2\operatorname{acc}(h,x)-1$. By orthogonality, $\sum_x\widehat u(x)^2=2^{-d}\sum_a u(a)^2=1$. The strings with correlation at least $2^{1-\delta d}$ therefore form a list of size at most $2^{2\delta d}/4$. Apply the first assertion to this list with $\eta=1-2\delta$. If the predictor randomizes on the test input, take $u(a)$ to be the conditional mean of its sign. The same calculation gives a sum of squares at most one.
\end{proof}

\section{The effect of polynomial structure}\label{sec:bias}
Two different polynomials can agree on most inputs. For example, zero and $x_1x_2$ agree on three quarters of the cube. Their signs have inner product $1/2$, so the orthogonality calculation of Section~\ref{sec:variance} breaks down. We need an average statement. If the learner still assigns small weight to each polynomial, on how many inputs can the polynomials strongly favor one label?

\subsection{Rank and cancellation}
For a binary vector $x$, let $\phi_j(x)$ list the values at $x$ of all multilinear monomials of degree at most $j$, including the constant. The \emph{evaluation rank} of a set of points is the dimension over $\FF$ of the span of their evaluation vectors. We need a bound on the number of points whose vectors lie in a space of given dimension. Related estimates appear in Abbe, Shpilka and Wigderson~\cite[Lemma~4.10 and Appendix~B]{asw} and Golovnev et al.~\cite[Corollary~7]{gghny}. We include a proof of the form used here.

\begin{lem}[Rank]\label{lem:rank}
For each fixed $j\ge1$ there is a constant $C_j$ such that for any nonempty set $Y$ of binary vectors of a common length, if $\rank\{\phi_j(y):y\in Y\}\le t$, then $|Y|\le 2^{C_j t^{1/j}}$.
\end{lem}

\begin{proof}
We first map $Y$ into a smaller cube where its image occupies at least half the points. Put $M=|Y|$, $a=\ff{\log M}$ and choose a linear map into $\FF^a$ by independent fair matrix entries. Distinct points have the same image with probability $2^{-a}$. Let $m_z$ count the points of $Y$ mapping to $z$. Counting ordered pairs with equal images gives
\[
                 \E\sum_zm_z^2=M+M(M-1)2^{-a}.
\]
For a map with at most this many collisions, Cauchy--Schwarz gives an image $Z$ of size at least $M^2/(M+M(M-1)2^{-a})\ge2^{a-1}$. Composing with the map preserves the degree bound. Pullback is injective on functions on $Z$ because each point of $Z$ has a preimage in $Y$. Each degree-at-most-$j$ evaluation column on $Z$ pulls back to a linear combination of such columns on $Y$. Thus the evaluation rank of $Z$ is at most $t$.

On the whole $a$-cube the evaluation rank is $D_j(a)$ by uniqueness of the coefficients. Take $D_j(a)$ independent rows and translate all their inputs by the same vector. Translation is an invertible linear operation on the space of polynomials of degree at most $j$, so the new rows remain independent. Under a uniform translation each point lands in $Z$ with probability at least $1/2$. Some translate thus has at least $D_j(a)/2$ rows in $Z$. Thus $2t\ge D_j(a)$. If $a\ge j$, then $\binom aj\ge(a/j)^j$ by comparing the factors $(a-i)/(j-i)$ for $0\le i<j$. Hence $a\le j(2t)^{1/j}$. This also holds for $a<j$ since the constant column gives $t\ge1$. As $\log M<a+1$, we can take $C_j=2j+1$.
\end{proof}

We next bound the correlation of a random polynomial with any fixed signs on a set of inputs. Here $P$ is uniform on the \emph{full} family $\cP_r(n)$. For uniform inputs on the whole cube, Ben-Eliezer, Hod and Lovett~\cite[report version, Claims~2.1 and~2.2]{bhl} express bias moments through cancellations of evaluation rows. They use monomials with one variable from one group and the remaining variables from another. Alrabiah et al.~\cite[Section~4.1, Lemma~3 and proof of Theorem~1]{agmr} give the moment identity for general input distributions and compare moments under a linear map.

Our inputs may be restricted to an arbitrary set $S$, so fixing some coordinates can determine others. We choose a projection with small fibers on $S$. We then multiply each projected monomial of degree at most $r-1$ by an original coordinate. These equations recover the points at a basis of positions even when the coordinates are dependent. For a related agreement estimate with a fixed function see Golovnev et al.~\cite[Theorem~16]{gghny}.

\begin{lem}[Signed moments on arbitrary sets]\label{lem:moment}
There is a constant $A_r$ with the following property. Let $S\subseteq\FF^n$ have size $M\ge1$ and choose fixed signs $\sigma_x\in\{-1,1\}$ on $S$. For every integer $k\ge1$,
\[
 \E_P\left|\sum_{x\in S}\sigma_x(-1)^{P(x)}\right|^{2k}
 \ \le\ M^k\, 2^{A_r k^{1+1/(r-1)}} .
\]
\end{lem}
\begin{proof}
Expand the even power as a sum over ordered tuples $(x_1,\ldots,x_{2k})\in S^{2k}$. If $\sum_i\phi_r(x_i)\ne0$, one of the fair coefficients enters the exponent an odd number of times. Averaging over that coefficient gives zero. Every remaining term has absolute value one. It therefore suffices to count tuples satisfying $\sum_i\phi_r(x_i)=0$, with repetitions allowed.

Choose a uniform random linear map $\Pi$ into $\FF^a$ for $a=\lfloor(\log M)/2\rfloor$. Writing $M_y=|S\cap\Pi^{-1}(y)|$, the expected value of $\sum_y(M_y-M2^{-a})^2$ is $M(1-2^{-a})$ by counting collisions. Fix a map for which this sum is at most $M$. Each fiber has at most $M2^{-a}+\sqrt M\le3\sqrt M$ points.

Put $y_i=\Pi x_i$ and $z_i=\phi_{r-1}(y_i)$. We describe a tuple by specifying some of its entries only through their images. Choose a set $I$ of positions such that $(z_i)_{i\in I}$ is a basis for all the $z_i$. There are at most $2^{2k}$ choices of $I$. If $|I|=t$, the images $y_i$ on $I$ can be specified in at most $(\sqrt M)^t$ ways.

For $i\notin I$, we specify $x_i$ itself. Its image $y_i$ must have evaluation vector in the span just specified. Apply Lemma~\ref{lem:rank} to the set of all such images, which has evaluation rank at most $t\le2k$. This gives at most $2^{C_{r-1}(2k)^{1/(r-1)}}$ images, each with at most $3\sqrt M$ preimages in $S$.

It remains to recover $x_i$ for $i\in I$. Each entry of the matrix $z_i x_i^{\mathsf T}$ is a polynomial of degree at most $r$ in $x_i$, since $\Pi$ is linear. The cancellation condition holds for every such polynomial. In characteristic two it gives
\[
  \sum_{i\in I}z_i x_i^{\mathsf T}=\sum_{i\notin I}z_i x_i^{\mathsf T}.
\]
The right side is known. This remains true when distinct inputs have the same image. We have specified the original input at every nonbasis position, even if its image occurs at a basis position too. In each column the coefficients of the independent vectors $(z_i)_{i\in I}$ are uniquely determined if a solution exists. These coefficients give the missing coordinates of all $x_i$ in $I$. To make the description unique we may choose the first basis in order of occurrence. Conversely, if a recovered point lies outside $S$ or has the wrong image, we discard the description. Hence even with repeated points the number of ordered tuples is at most
\[
 2^{2k}\max_{0\le t\le2k}(\sqrt M)^t
       \left(3\sqrt M\,2^{C_{r-1}(2k)^{1/(r-1)}}\right)^{2k-t}.
\]
Every term contains exactly $2k$ factors of $\sqrt M$. The logarithm of the remaining factor is at most $2k(1+\log 3)+C_{r-1}(2k)^{1+1/(r-1)}$. Thus $A_r=8r+2$ suffices for $C_{r-1}=2r-1$.
\end{proof}

\subsection{A bound on mean square bias}
The learner's target family may omit some lower-degree monomials. Let $\tau=D_r(n)-D$ be the number omitted. Since all degree-$r$ terms are present, $\tau\le D_{r-1}(n)=O_r(n^{r-1})$. We can use the full-family estimate by extending the distribution by zero. Relative to the full uniform law this increases the density bound by a factor $2^\tau$. The signs used below will depend on the distribution $\mu$. Once $\mu$ and $S$ are fixed, those signs are fixed before the polynomial in Lemma~\ref{lem:moment} is drawn.

\begin{lem}[Mean square bias]\label{lem:bias}
Let $\mu$ be a distribution on the allowed polynomials with $\max_P\mu(P)\le 2^{-D+h}$, $h\ge0$. There is a constant $K_r$ such that, with $B=K_r(1+h+\tau)^{1/r}$, every nonempty $S\subseteq\FF^n$ satisfies
\begin{align}
  \sum_{x\in S}|g_\mu(x)| &\le \sqrt{|S|}\,2^B, \label{eq:lone}\\
  \E_{x\text{ uniform}}g_\mu(x)^2 &\le (n+1)\,2^{-n+2B}. \label{eq:ltwo}
\end{align}
\end{lem}
\begin{proof}
Let $U$ be uniform on $\cP_r(n)$ and write $w(P)=2^{D_r(n)}\mu(P)$ after the extension. Then $\E_Uw=1$ and $w\le2^{h+\tau}$. Choose $\sigma_x$ to have the sign of $g_\mu(x)$, with either choice at zero, and set $Z(P)=\sum_{x\in S}\sigma_x(-1)^{P(x)}$. This makes the sum of absolute biases equal to $\E_U(wZ)$.

For an integer $k\ge1$ put $q=2k/(2k-1)$. Since $w^q\le w\,2^{(h+\tau)(q-1)}$, we have $(\E_Uw^q)^{1/q}\le2^{(h+\tau)/(2k)}$. H\"older's inequality and Lemma~\ref{lem:moment} give
\begin{align*}
 \sum_{x\in S}|g_\mu(x)|
 &=\E_U(wZ)\le(\E_U w^q)^{1/q}(\E_U|Z|^{2k})^{1/(2k)}\\
 &\le 2^{(h+\tau)/(2k)}\sqrt{|S|}\,2^{(A_r/2)k^{1/(r-1)}}.
\end{align*}
Put $v=1+h+\tau$ and take $k=\cc{v^{(r-1)/r}}$. Then $(h+\tau)/(2k)\le v^{1/r}/2$ and $k^{1/(r-1)}\le2v^{1/r}$. This proves~\eqref{eq:lone} with $K_r=A_r+1$. For~\eqref{eq:ltwo}, order the absolute biases from largest to smallest. Apply~\eqref{eq:lone} to the first $i$ points. The $i$th value is at most their average, hence at most $2^B/\sqrt i$. Sum the squares, use $\sum_{i=1}^{2^n}1/i\le1+n\ln 2$ and divide by $2^n$.
\end{proof}

In particular we may use
\begin{equation}\label{eq:nu}
           \nu(h)=(n+1)2^{-n+2K_r(1+h+\tau)^{1/r}}
\end{equation}
in~\eqref{eq:variance}. To see why an exponent of order $h^{1/r}$ arises, condition a uniform full polynomial to vanish on the coordinate cube in which only the first $t$ variables can be nonzero. This fixes $D_r(t)$ coefficients, so $h=D_r(t)$ and $\tau=0$. The bias is one on all $2^t$ points of that cube.

\head{A consequence for restricted truth tables.}
The binary Reed--Muller code of order $r$ consists of the truth tables of the full family $\cP_r(n)$. Each input indexes one coordinate of a codeword. Fix any nonempty set $S$ of coordinates and signs on it, both independently of a uniform full codeword. For all $u\ge u_0(r)$,
\[
 \Pr_P\!\left[\left|\sum_{x\in S}\sigma_x(-1)^{P(x)}\right|
       \ge 2^u\sqrt{|S|}\right]\le 2^{-c_r u^r}.
\]
Indeed, Markov's inequality and Lemma~\ref{lem:moment} give exponent $A_r k^{1+1/(r-1)}-2uk$. Taking $k=\lfloor(u/A_r)^{r-1}\rfloor$ yields the claim. The power $u^r$ is necessary for a bound uniform in $S$. On a coordinate subcube of dimension $t$ with all signs positive, the restriction is zero with probability $2^{-D_r(t)}$. On this event the threshold is attained at $u=t/2$.

\subsection{From bias to a sample lower bound}
A single level of tests now suffices. We test every time from the beginning of the stream, and pay for the number of tests by adding $\log m$ to the exponent of the error bound. In the range of interest this is at most $n$, whereas the number $D$ of unknown coefficients has order $n^r$.

A saved state can be useful even if the decoder cannot name the polynomial. Let it specify a rule $H$ for predicting the clean value at a new uniform input. Put $\operatorname{acc}(H,P)=\Pr_x[H(x)=P(x)]$, also averaging over any independent coins used at prediction time. We bound the probability, over training, of producing a rule with unusually high accuracy.

\begin{thm}[Recovery and prediction]\label{th:failure}
There are positive constants $C_r,\lambda_r$ such that, for sufficiently large $n$, if
\[
  1\le m\le 2^{n-\Delta},\qquad
  C_r\max\{D,b\}^{1/(r+1)}\le\Delta\le n ,
\]
then with $L=\lfloor\lambda_r\Delta^r\rfloor$ each of the following probabilities is at most $3\cdot 2^{-L}$.
\begin{itemize}\setlength{\itemsep}{1pt}
\item The true target belongs to a final list of at most $2^{D-2L}$ candidates.
\item The output rule satisfies $\operatorname{acc}(H,P)\ge 1/2+2^{-n/4}$.
\end{itemize}
These assertions include clean observations and independent flips. The constants are independent of $p$.
\end{thm}

\begin{proof}
Use $L$ successive thresholds with $\eta=n^{-r-2}$, $\lambda=2+\eta$, and set $\eps=2^{-L}$. The single cap multiplier $F=\lambda^{L-1}/(1-\eta)$ satisfies $\log F=L-1+O_r((L+1)\eta)\le L$ for all large $n$, since $L=O_r(n^r)$. Use one level in Section~\ref{sec:grids}, with $B=m$.

For a vertex with $\beta>\eps/m$, the smallest threshold is $\beta/F$. Whenever $M>a_i/2$, normalization on the deleted set gives maximum atom at most
\[
          \frac{F}{NM}\le\frac{2F^2m}{N\eps}\le\frac{2^h}{N},
          \qquad h=1+3L+\log m.
\]
Thus every $V_i$ in Lemma~\ref{lem:steps} is at most $m\nu(h)$. To choose constants, start with $C_r\ge1$. We have $\Delta=\Omega_r(n^{r/(r+1)})$ because $D\ge\binom nr$. In particular
\[
              n+\tau=O_r(n^{r-1})=o(\Delta^r),\qquad
              \log n=o(\Delta),
\]
where $r^2/(r+1)=r-1+1/(r+1)$. For example, take
\[
  \lambda_r=\min\{1/(8r!),\,1/(4(8K_r)^r)\}.
\]
For large $n$, $D\ge n^r/(2r!)$ and $2+n+\tau\le\lambda_r\Delta^r$. Thus $L\le D/4$ and $1+h+\tau\le4\lambda_r\Delta^r$, giving $K_r(1+h+\tau)^{1/r}\le\Delta/8$. These bounds are uniform over all choices of lower terms. Equation~\eqref{eq:nu} yields
\[
                  m\nu(h)\le(n+1)2^{-3\Delta/4}\le2^{-\Delta/2}.
\]
In~\eqref{eq:steps} the $L$ factors thus contribute at most $2^{-L\Delta/2}$. The logarithm of the prefactor is $O_r(L\log n)=o(L\Delta)$, giving $\rho_v\le2^{-L\Delta/3}$ eventually. Taking $C_r=(24/\lambda_r)^{1/(r+1)}$ in the theorem gives $L\Delta/3\ge4\max(D,b)$ since $L\ge\lambda_r\Delta^r/2$ eventually.

There are at most $m2^b$ tested vertices. With $T=F\le2^L$ their exceptional loss is at most $2^{1+L+n+b-L\Delta/3}\le2^{-L}$, using $L\le D/4$ and $D=\Omega_r(n^2)$. The live part of the list contributes $KF/N\le2^{-L}$. Together with $\eps=2^{-L}$ these are the three terms of~\eqref{eq:charge}.

To pass from lists to prediction, fix a rule and list the targets on which it attains the stated accuracy. Suppose the list has more than $2^{D-2L}$ elements. Its uniform law $\mu$ then has largest atom at most $2^{2L}/N$. Using~\eqref{eq:lone} with $h=2L$ on the whole cube bounds the absolute average correlation by
\[
 \left|\E_x(-1)^{H(x)}g_\mu(x)\right|
        \le \E_x|g_\mu(x)|\le 2^{-n/2+\Delta/8}.
\]
But the correlation of each listed target with the rule is $2\operatorname{acc}(H,P)-1\ge 2^{1-n/4}$, a contradiction since $\Delta\le n$. The first assertion now applies. For a randomized rule with accuracy averaged over test coins, use its conditional mean sign in the same argument.
\end{proof}

\head{Consequence.} At any fixed $0\le\kappa<1$ and $m\le 2^{\kappa n}$, take $\Delta=(1-\kappa)n$. If $b=o(nD)$, the bound for a one-element list gives exact success at most $2^{-\Omega_{r,\kappa}(n^r)}$. Splitting the training runs at the stated accuracy threshold bounds the average test advantage over a fair guess by $2^{-n/4}+3\cdot2^{-L}$.

At fixed $r$ and $D\le b=o(nD)$ we can take $\Delta=C_rb^{1/(r+1)}=o(n)$. The singleton list then rules out recovery with probability $2/3$. This proves the lower bound of Theorem~\ref{thm:fixed-degree}. Appendix~\ref{sec:single} records a different finite inequality that uses ordinary moments in place of the successive thresholds.

\section{List size for clean data}\label{sec:lists}
Two steps give the list estimates in Section~\ref{sec:partial}. We first limit the concentration of the target at a final vertex. We then exhibit a small record that leaves few possible targets. The cap at the last layer determines the coefficient in the first step. We therefore treat that cap separately when $\Delta$ is comparable to $(db)^{1/3}$.

\subsection{Bounding the gain}
Suppose first that $S=m$ in Theorem~\ref{th:list}. Fix all inputs and the independent tape. Before revealing the labels the target is still uniform. The $2^m$ possible label strings specify at most $2^m$ lists, whose union contains at most $2^m K$ targets. Thus coverage is at most $2^m K/N$, which is at most $2^{-\xi S}$ for the list size in the theorem.

Now take $S=b/\Delta$ in the growing case and put $\zeta=\xi/2>0$. For this case use $\eps=2^{-S}$ and $u_1=\cc{(1+\zeta)b/\Delta}$. For the constant number of equations in Corollary~\ref{cor:steps}, take $\eps=n^{-2}$ and $u_1=t+1$. Both choices use the grids of Section~\ref{sec:grids} with spacing parameter $\eta=1/n$. At an exceptional vertex of level $i$ we may bound each relative variance factor by
\[
              \nu\big(\log(2TF_i/\delta_i)\big).
\]
Indeed, $M>a_j/2$ for the $j$th threshold implies $M>\delta_i/(2F_i)$, and the cap on parent entries is $T/N$.

\head{Parity.}
Take $H=\cc{\sqrt{n\Delta/b}}$, $B=\cc{m^{1/H}}$, and $u_i=\cc{4b/\Delta}$ at every finer level $i\ge2$. In both cases $nb=o(\Delta^3)$, and $b\ge n$ eventually in the growing case. In the constant case $b/n\to c\ge1$ suffices. We have
\[
 \log B\le n/H+1=o(\Delta),\qquad
 \log T=O_\zeta(Hb/\Delta)=o(\Delta),\qquad
 \log(H/\eps)=o(\Delta).
\]
For the middle estimate, $Hb/\Delta\le\sqrt{nb/\Delta}+b/\Delta$ and both terms are $o(\Delta)$ since $\Delta\le n$. Also $\log n=o(\Delta)$. For the corollary the implicit constants may depend on $c,\kappa$ instead of $\zeta$. These estimates hold uniformly over all levels, since $F_i\le T$. The interval length times the variance factor is bounded by
\[
     \frac m{B^{i-1}}\frac{2TF_i HB^i}{N\eps}
               = 2^{-\Delta+o(\Delta)} .
\]
This bounds every $V_j$ in the test at level $i$, in particular $V_1\le1$ eventually. The logarithm of the prefactor in~\eqref{eq:steps} is $O(u_i\log n)=o(u_i\Delta)$. Thus each exceptional reference probability is at most $2^{-u_i(\Delta-o(\Delta))}$ uniformly in the level. Level one has only $B$ test times. Its total loss is at most
\[
              2T B\,2^{b-u_1(\Delta-o(\Delta))}=2^{-\Omega(b)}.
\]
In the constant case the strict inequality $(t+1)(1-\kappa)>c$ pays for the $B$ tests. Charging all $m$ times here could exhaust this margin. In the growing case $u_1\Delta\ge(1+\zeta)b$, while $\log T+\log B=o(\Delta)=o(b)$. At finer levels we chose more thresholds, so we can count all $m$ times together. Their loss is at most $2Tm\,2^{b-4b(1-o(1))}=2^{-\Omega(b)}$, using $\log m\le n\le(1+o(1))b$.

\head{Polynomials.}
Take $H=1$, $B=m$ and $T=F_1$. The argument of $\nu$ is then $h=\log(2TF_1 m/\eps)=O_\zeta(n+b/\Delta)$. Since $D\le b=o(\Delta^{r+1})$ and $D=\Omega_r(n^r)$, both $b/\Delta$ and $n+\tau$ are $o(\Delta^r)$. By~\eqref{eq:nu} this gives $m\nu(h)\le2^{-\Delta+o(\Delta)}$. Again $V_1\le1$ eventually and $\log n=o(\Delta)$ absorbs the prefactor per threshold. We can sum over all times. The loss is at most $2Tm\,2^{b-u_1(\Delta-o(\Delta))}=2^{-\Omega_\zeta(b)}$ because $\log m+\log T=o(b)$.

\head{Reading the final cap.}
In the growing case $\log F_1\le(1+\zeta)S+o(S)$. For $K\le2^{D-(1+\xi)S}$ the middle term of~\eqref{eq:charge} is at most $2^{-(\xi/2-o(1))S}$. Adding the two losses proves the exponential bound. For the constant case $F_1=(1+o(1))2^t$, so coverage is at most $o(1)+(1+o(1))K2^{t-n}$. This proves the lower bounds on list size.

\subsection{Keeping equations that fit}
For this construction only, take $r=1$ for parity. Set
\[
 s=\min\{n,\cc{\Delta+(r+3)\log n}\},\qquad
 k=\min\left\{m,\ff{\frac{b-\cc{\log(b+1)}}{s+1}}\right\}.
\]
Keep a sample if all its coordinates outside $[s]$ are zero, stopping after $k$ such samples. The cost is $s+1$ bits per sample, including the label. The reserved $\cc{\log(b+1)}$ bits hold the count since $k\le b$. In the growing case $\log n=o(\Delta)$, so $s/\Delta\to1$ and $k=(1+o(1))S$. In the constant case keep $k=t$ equations. The strict inequality $c>t(1-\kappa)$ leaves a positive multiple of $n$ bits beyond $t\Delta$ for the extra coordinates, labels and count.

When $s=n$ every sample qualifies. Otherwise the expected number of hits is $m2^{s-n}\ge n^{r+3}$. For parity $k=o(s)$ since $b/\Delta^2=o(1)$, and for higher degrees $k=o(s^r)$. Hence a binomial lower-tail bound makes the probability of a shortfall $o(1)$.

Condition on the positions of the qualifying samples. Their inputs are independent and uniform on the smaller cube. For parity each new row lies in the span of its predecessors with probability at most $2^{k-s}$. For polynomials, let $Y$ consist of the inputs on that cube whose allowed evaluation rows lie in the preceding span. Add back the missing columns of degree less than $r$. The evaluation rank on $Y$ increases by at most $D_{r-1}(s)$, so it is at most $k+D_{r-1}(s)=o(s^r)$. By Lemma~\ref{lem:rank}, $|Y|\le2^{o(s)}$ if $Y$ is nonempty. The chance of dependence at this position is consequently at most $2^{-s+o(s)}$. In both families the sum of these probabilities over the $k$ positions tends to zero.

If the $k$ rows are independent the consistent list has size $2^{D-k}$. Use an empty list on any failure. This gives the asserted high coverage. Since $\log\cc{\pi 2^D}=D+O_\pi(1)$, combining the two directions and letting $\xi$ decrease to zero proves Theorem~\ref{th:list}.

In the constant case the complete good record leaves a uniform target on the solution set. Selection used only the inputs and ignored all discarded labels. If the probability of the good event is $p_n\to1$, output the first $\cc{\pi 2^{n-t}/p_n}$ solutions in a fixed order on that event. For large $n$ this many solutions exist, and the coverage is at least $\pi$. This proves Corollary~\ref{cor:steps}.

\head{What happens at an integer?}
If $t=c/(1-\kappa)$ is integral, the converse with $u_1=t+1$ still holds. When $b-t\Delta\to+\infty$, replace the support overhead $(r+3)\log n$ by its minimum with $(b-t\Delta)/(2t)$ and store a count only up to $t$. The expected hits still diverge, so the same limit holds. With bounded slack we can always retain $t-1$ equations. At $b=n$, $\kappa=1/2$ and $\pi=2/3$, this leaves the limiting lower and upper bounds $1/6$ and $1/3$ for $K^*_\pi/2^n$.

\subsection{A separate test at the final time}\label{sec:ratio-proof}
\begin{proof}[Proof of Theorem~\ref{th:ratio}]
Set $h=d/R$. As in Corollary~\ref{cor:move}, $qh=R$, $q,h\to\infty$ and $R=o(d)$. The preceding construction with $s=\cc{\Delta+4\log d}$ stores
\[
 j=\ff{\frac{b-\cc{\log(b+1)}}{s+1}}\sim q/\lambda
\]
equations. Here $j=o(s)$ since $q/R=1/h$. The expected number available is at least $d^4$, and the probability of a dependence given enough rows is less than $2^{j-s}$ by summing $2^{i-s}$ for $0\le i<j$. Thus the list of $2^{d-j}$ solutions has coverage tending to one, with an empty list in case of failure. This gives the lower bound on $G_\pi/q$.

For the other direction, the final time has a special role. We can test it from time zero with a smaller cap because no later test uses it as a starting point. Use the grids of Section~\ref{sec:grids} with $B=\cc{m^{1/H}}$. At time $m$ take the cap $2^{k_0-d}$. At any other positive time of level $i$ take $2^{k_0+ik-d}$. Put $A=k_0+Hk$. The increases in the cap exponent are at least $k$ for the intermediate tests and exactly $k_0$ for the final one. Indeed, an intermediate test at time $t<m$ starts at zero or at a time of level at most $i-1$, strictly before $t$. Its interval cannot include the cap at $m$. The test at $m$ starts at zero even if there are other level-one times.

For one clean row per update the cost in Lemma~\ref{lem:layer-loss} is $c_i=1$. The sum $s$ in that lemma is at most $m2^{A-d}$ for the final test and $m2^{A-d}/B^{i-1}$ for an intermediate test of level $i$. There are at most $B^i$ such tests. Whenever $k^2,k_0^2\le2b$, the result is
\begin{equation}\label{eq:two-losses}
 \Pr(X\text{ in list})\le K2^{k_0-d}
   +32\,2^{A-\Delta}\left(2^{b/k_0+k_0/2}
                  +HB\,2^{b/k+k/2}\right).
\end{equation}

Fix $c>1/(\lambda-x)$. Choose $x<z<1$ so close to $x$ that $z+1/c<\lambda$. Since $z+2/\sqrt z$ decreases on this interval, $z+2/\sqrt z<\lambda$ as well. Take
\[
 H=\cc{\sqrt z\,h},\qquad k=\cc{\sqrt z\,q},\qquad k_0=\cc{cq}.
\]
Both squared jumps are $o(b)$. We have $A/R\to z$ and $(\log B)/R\to1/\sqrt z$ because $\log m\sim d$. The logarithms of the two loss terms in~\eqref{eq:two-losses}, divided by $R$, converge respectively to
\[
             z+1/c-\lambda\qquad\text{and}\qquad z+2/\sqrt z-\lambda .
\]
Both limits are negative. Coverage at least $\pi$ therefore requires $K\ge(\pi-o(1))2^{d-k_0}$. It follows that $\limsup G_\pi/q\le c$. Let $c$ decrease to $1/(\lambda-x)$.
\end{proof}

Appendix~\ref{sec:checkpoint-limit} explains why optimizing the placement of these tests alone cannot lower the two constants $3$ and $1/(\lambda-x)$.
\section{Recovering the answer with little workspace}\label{sec:upper}
How can we finish learning if nearly every bit of the record already belongs to the answer? For polynomials we choose the order in which the coefficients will take their permanent places. We leave a small family of related coefficients to the end and use their positions as working space. For parity we set aside some of the possible values of the answer itself. Both arguments use the uniform distribution of the target.

\subsection{Learning one coefficient}\label{sec:subcube}
To isolate a coefficient $a_T$, choose $k$ variables that include those in $T$. The inputs that vanish outside these variables form a \emph{coordinate subcube}. Each fresh input lands there with probability $2^{k-n}$. On this cube every term involving an outside variable vanishes. The remaining terms have their original coefficients.

For example, to learn an edge we can wait for vertex sets contained in a group of $k$ vertices that includes its endpoints. We can then reconstruct the induced graph on this group. We save the one edge we wanted and reuse the working space for another group.

\head{Decoding on the smaller cube.}
First consider the distance between two different polynomials of degree at most $r$ on $k$ variables. In their difference, choose a monomial of largest degree. Fix the variables outside it arbitrarily. Its coefficient stays one, because no larger monomial can contribute to it. By uniqueness of multilinear representation, the restricted difference is nonzero somewhere. Thus the original polynomials differ on at least a $2^{-r}$ fraction of the cube.

Count a loss of one for a prediction different from the observed label and zero otherwise. On an input where the polynomials differ, the wrong polynomial has expected loss $1-p$ and the true one has expected loss $p$. Their expected losses therefore differ by at least $\delta=(1-2p_0)2^{-r}>0$ under a uniform input.

We may decode over the full family even when some lower terms are known to be absent. Use $R=\lceil A D_r(k)\rceil$ independent examples on the $k$-cube and minimize the number of disagreements over all $2^{D_r(k)}$ candidates. For a fixed competitor, the differences of the two zero-one losses lie in $[-1,1]$ and have mean at least $\delta$. Hoeffding's inequality bounds the probability it ties or wins by $\exp(-R\delta^2/2)$. The union bound over competitors costs at most $2^{D_r(k)}$. For example, $A=4\ln(2)/\delta^2$ makes the probability of a decoding error at most $2^{-D_r(k)}$, uniformly over the true polynomial and all $p\le p_0$.

\head{Collecting the examples.}
Fix a coefficient $a_T$ and its $k$-set as above, with $k\ge r$. Allocate a fresh window of $\cc{2R\,2^{n-k}}$ examples. Call a sample a \emph{hit} if its input is in the chosen subcube. Save the first $R$ hits and a count capped at $R$. The expected number of hits is at least $2R$, so the binomial lower-tail bound gives probability at most $\exp(-R/4)$ of a shortfall. Conditional on the hit positions, the retained inputs are independent and uniform on the subcube and the label errors remain independent.

At the end of the window write zero if there were too few hits. Otherwise minimize disagreements and write just the coefficient of $T$, breaking ties in a fixed order. Each hit takes $k$ input bits and one label bit. At a sample boundary the working record therefore uses
\[
 W(k)=R(k+1)+\lceil\log(R+1)\rceil+O(1)=O_{r,p_0}(k^{r+1})
\]
bits. The public layer determines the coefficient, the subcube and the window boundaries. The minimization is part of an unrestricted state transition.

\subsection{Finishing with exactly the answer space}\label{sec:star}
\begin{proof}[Proof of the upper bound in Theorem~\ref{thm:fixed-degree}]
For each coefficient we set aside one position in the record. Until we write a coefficient for the last time, we can use its position for work. The order matters because the largest calculation must take place while many of these positions are still free.

\head{First learn terms using an outside variable.}

Set $s=\lfloor n/2\rfloor$. Split the coefficients into those supported inside $[s]$ and all others. Write $D_{\rm in}$ for the size of the first group. Leave that group unfilled while learning the second. Since $D_{\rm in}\ge\binom sr$ and $D\le D_r(n)$, for large $n$
\[
  b-(D-D_{\rm in})\ \ge\ (D_{\rm in}/D)b\ \ge\ c_r b .
\]
The first inequality is equivalent to $(D-D_{\rm in})(b/D-1)\ge0$. Fix a sufficiently small $c>0$ and take $k=\ff{c\,b^{1/(r+1)}}$ so that $W(k)\le c_r b$. Since $D\le b=o(nD)$, we have $k=o(n)$ and $k=\Omega_{r,p_0}(n^{r/(r+1)})$.

Use a separate subcube window for each coefficient involving an outside variable. The inequality above guarantees enough space even for the last of these coefficients. The union of the error events has probability $o(1)$ because there are only $O_r(n^r)$ windows. Each uses $O_{r,p_0}(k^r2^{n-k})$ examples, for a total of at most $\poly(n)\,2^{n-k}$.

\head{Reduce to the inside variables.}
We now have at least $D_{\rm in}$ positions available. From each subsequent label subtract the terms already learned, evaluated at the current input. To bound the probability of error, consider an ideal run in which the subtraction uses the true coefficients. Its remaining label evaluates a polynomial $P_{\rm in}$ in the first $s$ variables, with the original error bit. The two runs agree as long as all earlier coefficients were learned correctly. This comparison lets us bound each stage's error without conditioning on success in the preceding stages.

\head{Leave a star until last.}
For a graph, reserve the edges from a single vertex to all the others in $[s]$. These edges form a star. The following choice serves the same purpose for general $r$.

Choose an $(r-1)$-set $A\subseteq[s]$. Reserve the $q=s-r+1$ coefficients of the sets $A\cup\{i\}$ for $i\in[s]\setminus A$. They all exist by hypothesis. For each other allowed $T\subseteq[s]$, the coefficient of the residual polynomial $P_{\rm in}$ is
\[
 a_T=\sum_{U\subseteq T}P_{\rm in}(\mathbf 1_U)\pmod 2 .
\]
Here $\mathbf 1_U$ denotes the indicator of $U$ in the first $s$ coordinates. For example, if
$P(x_1,x_2)=a_{\varnothing}+a_1x_1+a_2x_2+a_{12}x_1x_2$, then
\[
 a_{12}=P(1,1)+P(1,0)+P(0,1)+P(0,0)\pmod 2.
\]
In the general sum a term indexed by $V\subseteq T$ occurs $2^{|T|-|V|}$ times, which is even unless $V=T$. All other terms vanish. This proves the formula, including $T=\varnothing$. Each reserved support has size $r$, so the only way it could be contained in $T$ would be equality. Our choice of $T$ rules this out. The evaluations in the sum therefore use none of the reserved coefficients.

Give each required evaluation a fresh window of $2n^2 2^s$ examples. The expected number matching the designated first $s$ input bits is $2n^2$. Take the majority of the first $n^2$ matching labels, using a fixed default on ties or a shortfall. The probability of a shortfall is at most $\exp(-n^2/4)$, and that of a majority error given enough matches is at most $\exp(-2n^2(1/2-p_0)^2)$. There are at most $2^r D$ such windows. The public index specifies $T$ and $U$. The number of hits, the number of ones among them and a running parity have at most $2(n^2+1)^2\le2^q$ joint values for large $n$. On the last observation of a window the learner incorporates that observation before deciding the majority. It adds the decision to the running parity and clears the counters within the same update. On the last window for $T$ it writes the resulting bit into the position for $T$. After the final nonstar coefficient is written, the same $q$ bits are free for the next phase.

\head{Recover the last $q$ bits.}
Subtract all the nonstar terms. As before, analyze subtraction with their true coefficients. Let $v$ consist of the unknown star coefficients in increasing order of the remaining vertex. We now see

\[
 Y'=\left(\prod_{a\in A}x_a\right)(v\cdot x_{[s]\setminus A})+e,\qquad v\in\FF^q .
\]
The product of the bits in $A$ equals one with probability $2^{1-r}$. On those rows the remaining label is a noisy parity in $q$ variables. For each candidate $w\in\FF^q$, allocate a public window of $n^2$ fresh rows. Give a row the score
\[
  \ind_{\{x_a=1\ \forall a\in A\}}(-1)^{Y'+w\cdot x_{[s]\setminus A}}.
\]
If $w=v$ the mean score is at least $\eta=2^{1-r}(1-2p_0)$. For every other candidate it is zero, since the nonzero linear form $(v+w)\cdot x_{[s]\setminus A}$ is fair and independent of the bits in $A$. Accept when the average exceeds $\eta/2$. Apply Hoeffding's inequality to the scores in $[-1,1]$ in each window, even those skipped after an earlier acceptance. An incorrect decision requires a deviation of at least $\eta/2$ in a specified direction. The probability of any wrong test outcome is therefore at most $2^q\exp(-n^2\eta^2/8)$.

\head{Encode the score and the accepted answer.}
At $b=D$ even a single extra bit to mark completion would exceed the budget. We instead distinguish working records from accepted answers by the patterns they use. Reserve $2n^2+1$ of the $2^q$ patterns for the possible scores $-n^2,\ldots,n^2$. Assign each remaining pattern to a different candidate, in a fixed order. Skip the windows of candidates without an assigned pattern.

After a failed test reset the score to zero. At the end of the last window the zero-score pattern becomes a permanent failure state and decodes to a fixed default. After a successful test store the assigned answer pattern and leave it unchanged. The public index specifies which interpretation of the zero score applies. These operations use exactly the $q$ reserved bits.

\begin{table}[!ht]
\centering
\small
\begin{tabularx}{\linewidth}{@{}l>{\raggedright\arraybackslash}X>{\raggedright\arraybackslash}p{0.25\linewidth}@{}}
\toprule
Phase & Information in the saved state & Space bound \\
\midrule
Outside coefficients & $D-D_{\rm in}$ completed coefficients and one subcube-decoding record & $D-D_{\rm in}+W(k)\le b$ by the choice of $k$. \\
Inside coefficients & Outside coefficients, completed nonstar inside coefficients, two counters and one running parity & $D-q+O(\log n)\le D$ for large $n$, since $q=\Theta(n)$. \\
Star recovery & All nonstar coefficients and one $q$-bit score/answer code & Exactly $D$ bits. \\
Final state & Nonstar coefficients and the decoded star answer or a default & Exactly $D$ bits. \\
\bottomrule
\end{tabularx}
\caption{Saved-state accounting in the polynomial upper bound. The public sample index specifies the current coefficient, evaluation and candidate, so these indices require no additional saved bits.}
\label{tab:exact-memory}
\end{table}

Table~\ref{tab:exact-memory} counts what survives each update. The minimization over candidate polynomials, for example, finishes within an update, as permitted by Definition~\ref{def:budget}.

Let $U$ be the set of $2n^2+1$ star answers without patterns, fixed before training. Let $F_1$ be an error in the outside phase, $F_2$ a wrong evaluation in the inside phase with the true outside terms subtracted, and $F_3$ a wrong decision in any of the scheduled star tests with all true nonstar terms subtracted. Define these events on the same stream, including windows the learner would skip. Outside $F_1$, the actual inside evaluations agree with their ideal versions. Outside $F_1\cup F_2$, every star test that is run has its ideal outcome. Thus
\[
  \Pr(\text{failure})\le\Pr(F_1)+\Pr(F_2)+\Pr(F_3)+(2n^2+1)2^{-q}=o(1).
\]
The last summand is $\Pr(v\in U)$ under the original uniform target law. Conditioning on earlier success could change the law of $v$.

\head{Count the samples.}
The outside phase uses at most a polynomial in $n$ times $2^{n-k}$ samples. The remaining evaluations use at most $2^rD\cdot2n^2 2^s$, and the star uses $2^q n^2$. Since $s\le n/2$, $q\le s$ and $k=o(n)$, we obtain
\[
                    \log m\le n-k+O_{r,p_0}(\log n).
\]
Here $k$ grows faster than $\log n$, so we can absorb the logarithmic term by reducing the constant in the claimed saving. This proves the upper bound. The lower bound was proved after Theorem~\ref{th:failure}, and~\eqref{eq:readout} handles $b<D$.
\end{proof}

\subsection{Parity at the endpoint}\label{sec:dbit}
For parity we divide the unknown word into a long prefix and a short suffix. The public sample index tells the learner which prefix to try. During that trial the record needs to hold only the information for learning and checking the suffix. As in the last phase of the polynomial construction, we must distinguish these working records from answers that have already been accepted.

\begin{proof}[Proof of part (b) of Theorem~\ref{thm:main}]
\emph{The schedule.}
Put $k=\cc{4\log d}$ and $g=d-k$. Call the first $g$ bits of a string its \emph{prefix} and the last $k$ bits its \emph{suffix}. The learner tries all $g$-bit prefixes in a fixed public order, each on its own interval of $k^2+d^2$ rows. This fits into $2^d$ rows because $2^k\ge d^4$ and $k^2+d^2\le2^k$ for large $d$. Both the prefix being tried and the position within the trial are functions of the public layer, so they cost no memory.

\emph{One trial.}
Fix the threshold
\[
 \tau=\tfrac12-k^{-1/4}.
\]
Write the current row as $(a_1,a_2)$ in prefix and suffix coordinates. In the trial for prefix $u$, store $(a_2,Y-a_1\cdot u)$ for each of the first $k^2$ rows. If $u$ is correct, the adjusted label is a noisy parity of the suffix alone. Choose the suffix with the fewest disagreements on these rows, breaking ties lexicographically. The resulting full word is now fixed. Test it on the next $d^2$ rows and accept it if the fraction of disagreements is at most $\tau$.

\emph{The true prefix.}

In the trial of the true prefix, the true suffix has independent disagreement bits of mean $p$ on both intervals. For each fixed $p<1/2$ we eventually have $\tau-p\ge(1/2-p)/2$. By Hoeffding's inequality the probability that the true word exceeds the threshold on either interval is at most
\[
               \exp(-2k^2(\tau-p)^2)+\exp(-2d^2(\tau-p)^2)=o(1).
\]
For any wrong suffix the disagreement with the true equation contains a nonzero parity of a uniform row. Adding independent noise leaves it fair. The chance its first disagreement fraction is at most $\tau$ is at most $\exp(-2k^{3/2})$. A union bound over fewer than $2^k$ wrong suffixes still gives $o(1)$. Thus with probability tending to one the true suffix strictly beats every competitor and passes the fresh test.

\emph{Wrong candidates.}
Consider a trial for any prefix. Conditional on the target and the data used to choose the candidate, an incorrect word disagrees with each new label with probability $1/2$. The check uses fresh rows, so its chance of passing is at most $\exp(-2d^2/\sqrt k)$. Analyze the schedule as if all trials ran to completion. The sum of these bounds over the $2^g$ checks tends to zero.

\emph{The encoding.}
We count all patterns required while the search is active. The $k^2$ training pairs take $k^2(k+1)$ bits after padding, and the layer specifies the number already present. At the last training update the learner can replace them by a $k$-bit suffix and a disagreement count initially equal to zero. This count has $d^2+1$ possible values. Allowing also an empty record and a persistent failure record, reserve $M$ patterns, where
\[
 M=2^{k^2(k+1)}+2^k(d^2+1)+2=2^{O(k^3)}.
\]
For large $d$, $M<2^d$. Choose a set $E\subseteq\FF^d$ of $M$ words before training. Use the remaining $2^d-M$ patterns for the words outside $E$, one per word. When a word outside $E$ passes, its pattern becomes a \emph{frozen answer} and stays fixed on all subsequent inputs. A passing word in $E$, or the end of all trials with no pass, sends the learner to the failure record. That record also stays fixed. All patterns without an assigned answer decode to a fixed default.

\emph{The analysis.}
In the schedule with every trial run, let $F_{\rm true}$ denote failure to find and accept the target in its own trial, and $F_{\rm wrong}$ acceptance of any incorrect word. We have shown that $\Pr(F_{\rm true})+\Pr(F_{\rm wrong})=o(1)$ for each fixed $p<1/2$. Outside these events the learner freezes the true answer provided $X\notin E$. Since $E$ was chosen in advance, $\Pr(X\in E)=M/2^d$. Thus
\[
 \Pr(\widehat X\ne X)\le
 \Pr(F_{\rm true})+\Pr(F_{\rm wrong})+M/2^d=o(1).
\]
All working, failure and frozen patterns fit in the $2^d$ states. The threshold and the schedule are independent of $p$.
\end{proof}

\head{A noiseless trade-off.}
For clean rows the same strategy gives an upper bound on the leading memory coefficient at each fixed $0<\kappa<1$. Use prefix trials with $k=\cc{(1-\kappa)d+4\log d}$ at $m=\ff{2^{\kappa d}}$. In each trial, solve for the suffix by Gaussian elimination on $k+\cc{2\log d}$ fresh rows. The suffix matrix of the true prefix has column rank $k$ except with probability at most $d^{-2}$. Each nonzero vector lies in its kernel with probability at most $2^{-(k+2\log d)}$, and a union bound over the $2^k-1$ nonzero vectors gives $d^{-2}$. Accept only a consistent solution of full rank that also agrees with another $2d$ fresh rows. Each incorrect candidate passes the fresh test with probability $2^{-2d}$, so even $2^d$ tests cost at most $2^{-d}$ in false acceptance probability. There are $2^{d-k}\le 2^{\kappa d}/d^4$ trials, each using at most $4d$ rows for large $d$, so their total length fits in $m$.

The true suffix passes every fresh check. To store the equations, call the leading one of a nonzero row its \emph{pivot}. In reduced row echelon form the pivot columns are distinct unit vectors. Once we specify their locations and order the rows by pivot, we need only the entries in the other columns. At rank $j$ this takes $k$ pivot indicators, $j(k-j)$ entries and $j$ labels. A consistency flag and separate codes for completed answers add at most $O(d)$ bits. The largest value of $j(k-j)$ is $\ff{k^2/4}$, giving the leading upper coefficient $(1-\kappa)^2/4$. The use of reduced systems and restrictions on the rows has a precedent in Raz~\cite[Remark~1.1, footnote~1]{raz}.

\subsection{Changing the set of unknowns during elimination}\label{sec:vary}
In a reduced system with $k$ pivots and $\ell$ free variables, the costly part of the record has $k\ell$ bits. The chance that the next row is useful depends on the sum $k+\ell$. This difference suggests varying the number of unknowns during elimination. We choose a sequence of pairs $(k,\ell)$ that keeps the product within budget while spending few steps near the smallest sum, where the wait is longest.

\begin{prop}\label{prop:adaptive}
For clean rows and $d\le b=o(d^2)$, a learner with $b$ saved bits succeeds with probability at least $2/3$ using the following number of fresh rows.
\[
 O\big(b^{1/4}2^{d-2\sqrt b}\big).
\]
\end{prop}
\begin{proof}
\emph{Parameters.}
In this proof use $R=\ff{\sqrt b}-10$, $K=\ff{R/2}$ and $s_0=2R+K$. Our first goal is to solve for the first $s_0$ coordinates. For large $d$ we have $s_0<d$ since $\sqrt b=o(d)$.

\emph{What the record represents.}
The \emph{active coordinates} are those currently present in the stored linear system. Initially they are the first $s_0$ coordinates and there are no equations. We maintain one invariant. The restriction of the true target to the active coordinates satisfies the stored equations. We accept a new row only when it vanishes outside the active set and increases the rank. Every accepted row gives a valid equation on the active coordinates.

Store the system in reduced row echelon form. Let $k$ be its rank and let $\ell$ be its number of free coordinates, that is, the number of active coordinates minus $k$. Call $s=k+\ell$ the size of the system, which is the number of active coordinates. The learner follows a path from $(0,s_0)$, taking one step for each independent equation it finds. The path has four parts.
\begin{enumerate}
\item Increase the rank at size $s_0$ from $(0,s_0)$ to $(K,2R)$.
\item For $\ell=2R-1,\ldots,R$, take $\big(\ff{R^2/\ell},\ell\big)$.
\item For $k=R+1,\ldots,2R$, take $\big(k,\ff{R^2/k}\big)$.
\item Increase the rank at size $s_0$ from $(2R,K)$ to $(s_0,0)$.
\end{enumerate}
Every pair on the path has $k\ell\le R^2$. The floors give this inequality in the two middle parts. In the first part $k\ell=k(s_0-k)$ is increasing for $0\le k\le K$, so its maximum is $K(s_0-K)=2RK\le R^2$. The fourth part follows by interchanging $k$ and $\ell$. Since
\[
 \frac{R^2}{i}-\frac{R^2}{i+1}<1\qquad(i\ge R),
\]
the floors in the second and third parts change by at most one at a time. Hence consecutive pairs differ by one of the increments $(1,-1)$, $(0,-1)$ and $(1,0)$. The last pair is $(s_0,0)$. The system then has full rank on all $s_0$ coordinates and determines the first $s_0$ bits.

\emph{How to move along the path.}
Insert the independent row first. This gives the change $(1,-1)$. Table~\ref{tab:coords} describes the adjustment if the next pair on the path calls for another change. To drop a pivot coordinate, eliminate it from every other row, then remove its column and pivot row. To restore a missing coordinate, add a zero column and treat the coordinate as unknown. Resolve choices by least index. A missing coordinate is available whenever needed. The size never increases in part two, and in part three it increases back to $s_0$ without exceeding it.

\begin{table}[!ht]
\centering
\small
\begin{tabularx}{\linewidth}{@{}lXc@{}}
\toprule
Desired change $(\Delta k,\Delta \ell)$ & Operation after insertion & Change in size $s$ \\
\midrule
$(1,-1)$ & Keep the active set. & $0$ \\
$(0,-1)$ & Drop a pivot coordinate and its pivot row. & $-1$ \\
$(1,0)$ & Restore a missing coordinate of the prefix as a zero column. & $+1$ \\
\bottomrule
\end{tabularx}
\caption{The three kinds of step in the proof of Proposition~\ref{prop:adaptive}. Inserting a row always changes $(k,\ell)$ by $(1,-1)$. The operation then brings the pair to the next pair on the path.}
\label{tab:coords}
\end{table}

\emph{Why the invariant survives.}
Each solution after a drop extends uniquely to a solution before the drop, since the deleted row prescribes the deleted coordinate. In particular the true vector restricted to the remaining coordinates is still feasible. Restoring a coordinate with a zero column permits either value, including the true bit. We make no use of discarded equations when we restore a coordinate. The entire change occurs within one update, before the next record is encoded.

\emph{How long we wait for independent rows.}
Fix the target and the history up to a pair $(k,\ell)$ with $s=k+\ell$. The next row vanishes off the active set with probability $2^{s-d}$. Independently, its active part lies outside the current row space with probability $1-2^{-\ell}$, since that space contains $2^k$ of the $2^s$ active rows. The probability of acceptance is therefore $2^{s-d}(1-2^{-\ell})$, even immediately after a change of size. This calculation needs no assumption about the posterior distribution of the target.

Before every step $\ell\ge1$. While waiting, the system stays fixed, so the mean wait is at most $2^{d-s+1}$. It remains to sum this bound over the starting pairs on the path.

The pairs in the first and fourth parts have size $s_0$, and there are $2K$ of them, so they cost $O(R2^{d-s_0})$. In the second and third parts, for $R\le i\le2R$,
\[
 s=i+\ff{R^2/i}\ge2R-1+\frac{(i-R)^2}{2R}.
\]
This follows from $i+R^2/i=2R+(i-R)^2/i$, the bound $i\le 2R$, and the loss of less than one from the floor. Consequently the middle terms sum to at most a constant times
\[
 2^{d-2R}\sum_{j\ge0}2^{-j^2/(2R)}=O\big(\sqrt R\,2^{d-2R}\big),
\]
where the sum is compared with the integral of a decreasing function. The expected number of rows needed for the prefix is therefore $O(\sqrt R\,2^{d-2R})=O(b^{1/4}2^{d-2\sqrt b})$.

\emph{Learning the remaining coordinates.}
Keep the solved prefix and initialize the $h=d-s_0$ suffix bits to zero. Subtract the prefix contribution from every fresh label. If the suffix part of the row is a unit vector, write the resulting bit into the corresponding position. Repeated writes to the same position agree.

If $i$ positions have yet to be seen, the probability of seeing a new one is $i2^{-h}$. Thus the expected time to visit all positions is $2^h\sum_{i=1}^h1/i=O(2^{d-s_0}\log d)$, negligible compared with the prefix bound since $K\gg\log d$. Only the analysis counts unseen positions. The learner continues to write until the public deadline.

\emph{The encoding.}
Reserve the marker $0000$ at the start of a word for an unfinished system. An active word consists of four initial zero bits, two $s_0$-bit masks for the active and the pivot coordinates, the $k\ell$ entries outside the pivot columns, the $k$ labels in pivot order, and a step index. The path has $2R+2K$ steps, so the step index has $2R+2K+1$ values. List the entries in increasing coordinate order and pad with zeros. Since $k\ell\le R^2$ and $k\le s_0$, the word has at most
\[
 4+3s_0+R^2+\cc{\log(4R+2)}\le R^2+\tfrac{15}2R+5+\log(4R+2)\le b
\]
bits eventually, because $b\ge(R+10)^2$. The masks and the step index determine $k$, $\ell$ and the positions of all entries, so the word can be decoded.

Once the prefix is solved, store the solved prefix followed by the suffix bits as a single word. Pad it on the right, so that its first four bits are fixed by the solved prefix. If the prefix begins with four zeros, the word would carry the marker of an unfinished system. In that case the learner returns to the initial code instead. This exception costs $1/16$ for a uniform target. Outside the exception, the word cannot be confused with an active word, and the correct writes to the suffix persist. Active words decode to a fixed default guess.

\emph{The success probability.}
Consider an ideal run with no marker collisions. Use a public deadline equal to the ceiling of eight times the deterministic upper bound just obtained for the expected completion time. Markov's inequality gives probability at most $1/8$ that the ideal run has yet to finish. The actual run agrees with it unless the target prefix begins with the marker, an event of probability $1/16$. A union bound gives failure probability at most $3/16$, so the success probability is at least $13/16\ge2/3$.
\end{proof}

\section{Memory at a prescribed sample count}\label{sec:scales}
So far we have fixed a memory budget and counted examples. We can also fix the length of the stream and ask how many bits a learner needs to succeed with probability at least $2/3$. For fixed degree $r\ge2$ the two bounds agree up to constants. For parity they leave a gap even in the order of growth.

\subsection{Fixed degree}
For the polynomial family of Theorem~\ref{thm:fixed-degree}, let $b^*(m)$ be the minimum number of saved bits at sample count $m$. Put $\Delta_+=\max(0,n-\log m)$.

\begin{cor}[Minimum memory]\label{cor:memory}
There exists $A=A(r,p_0)$ such that for every $m\ge AD$ and all sufficiently large $n$,
\[
       b^*(m)=\Theta_{r,p_0}\!\left(D+\Delta_+^{r+1}\right).
\]
\end{cor}
\begin{proof}
The final decoder requires $b\ge D$. If $\Delta_+\le C_rD^{1/(r+1)}$, this already gives the lower bound up to a constant. If $\Delta_+> C_rD^{1/(r+1)}$, Theorem~\ref{th:failure} with $\Delta=\Delta_+$ rules out all budgets $D\le b\le(\Delta_+/C_r)^{r+1}$.

For the upper bound first suppose $\Delta_+\ge n/4$. Save $\cc{A_0D}$ whole examples and choose an allowed polynomial minimizing the number of disagreements. The distance argument in Section~\ref{sec:subcube} gives success tending to one for sufficiently large $A_0=A_0(r,p_0)$. Take $A>A_0$ to allow for rounding. This uses $O_{r,p_0}(nD)=O_{r,p_0}(\Delta_+^{r+1})$ bits.

For $\Delta_+<n/4$, take $k=\lceil \Delta_++B\log n\rceil$ and use the subcube procedure on all $D$ coefficients, this time allocating a separate $W(k)$-bit record. For large $n$ this uses at most $O_{r,p_0}(n^{2r})2^{n-k}\le m$ samples if $B>2r+1$. The sum of the failure bounds is $o(1)$ as $D_r(k)=\Omega_r((\log n)^r)$ and $r\ge2$. The total state is $D+O_{r,p_0}(k^{r+1})=O_{r,p_0}(D+\Delta_+^{r+1})$.
\end{proof}

For instance, on graphs with $m=\ff{2^{n-n^{3/4}}}$ examples we obtain $b^*(m)=\Theta(n^{9/4})$. Near $b=D$ a constant-factor estimate cannot distinguish one bit per edge from two. The construction in Section~\ref{sec:star} is what lets us specify the budget exactly there.

\subsection{Clean parity}
For degree $r\ge2$ we used $n=o(\Delta^r)$ to absorb the cost of checking each layer. At degree one this would require $n=o(\Delta)$, which is impossible for a nonempty stream. For parity we instead use the estimate for a whole layer in Lemma~\ref{lem:layer-loss} and its consequence, Corollary~\ref{cor:move}. With one row per update we can take $W=m$.

Assume the labels are clean and $12d\le m\le 2^d$. Put $\Delta=d-\log m$.

\head{Two bounds at every scale.}
Let $b^*(d,m)$ denote the minimum number of saved bits for success probability at least $2/3$. There are absolute constants $c_1,c_2>0$ such that, for large $d$,
\[
 c_1(d+\Delta^3/d)\le b^*(d,m)\le c_2(d+\Delta^2).
\]

The readout bound gives $b\ge d$. For any sequence of successful learners with $d\le b=o(d^2)$, Corollary~\ref{cor:move} gives
\begin{equation}\label{eq:inverse-moving}
 \Delta\le(3+o(1))(db)^{1/3},
 \qquad b\ge(1/27-o(1))\Delta^3/d .
\end{equation}
Indeed, violation of the first estimate by any fixed positive amount in the coefficient along a subsequence would force success to tend to zero there. Cubing yields the second estimate. To see that the lower bound with an absolute constant holds at every scale, suppose $b/(d+\Delta^3/d)\to0$ along a sequence. Then $b=o(d^2)$ since $\Delta\le d$. The two lower estimates on $b$ contradict this limit.

For the upper bound, use the noiseless construction of Section~\ref{sec:dbit} with $k=\min(d,\cc{\Delta+4\log d})$. If $k=d$, then $\Delta\ge d-4\log d-1$, so $\Delta$ is of order $d$, and ordinary elimination on $d+\cc{2\log d}$ rows suffices. The condition $m\ge12d$ guarantees that there are enough rows, and the $O(d^2)$ bits it uses are $O(d+\Delta^2)$. Otherwise $k=\cc{\Delta+4\log d}$, each of the $2^{d-k}\le m/d^4$ trials takes at most $4d$ rows for large $d$, and the memory is $d$ bits for answers and $O(k^2)$ bits for the elimination, again $O(d+\Delta^2)$ in total.

\head{Near the endpoint.}
At $\log m=d-d^{3/5}+O(1)$ the term $\Delta^3/d$ has order $d^{4/5}$, so the stronger lower estimate is still the readout bound $d$. The sufficient budget has order $d^{6/5}$. More precisely, Proposition~\ref{prop:adaptive} gives the upper bound
\[
 \Delta^2/4+(\Delta/4)\log\Delta+O(\Delta)
\]
by taking $b=\cc{(\Delta+\frac12\log\Delta+C)^2/4}$ for a sufficiently large constant $C$. Here $\tfrac14\log b=\tfrac12\log\Delta+O(1)$ and $2\sqrt b-\tfrac14\log b=\Delta+C+\tfrac12+o(1)$, so the $O(b^{1/4}2^{d-2\sqrt b})$ examples in that proposition fit within $m$. Whether $O(d)$ saved bits suffice at this sample count remains open. Appendix~\ref{sec:checkpoint-limit} shows why changing the checkpoint times in two of our estimates cannot settle it.

\head{The coefficient at a fixed exponent.}
The bounds also leave a gap in the leading coefficient. For clean data at $\log m=d/2+o(d)$, the results give
\[
 \frac1{126}\le \liminf_{d\to\infty}\frac{b^*(d,m)}{d^2}
 \le \limsup_{d\to\infty}\frac{b^*(d,m)}{d^2}\le\frac1{16}.
\]
For the lower bound take $H=3$ in Section~\ref{sec:parity}, so $A=(1/3-\xi)d+o(d)$ for $\eps=2^{-\xi d}$, and let $\xi$ decrease to zero. The upper bound uses the prefix trials with $k=\cc{\Delta+4\log d}=d/2+o(d)$ and the reduced system encoding of Section~\ref{sec:dbit}. Does the ratio converge, and if so, what is its limit?

Two questions remain even for lists. At $b=n$ and $m=\ff{2^{n/2}}$, can one improve the limiting list fraction obtained by keeping a single independent equation? At the growing scale of Theorem~\ref{th:ratio}, does $G_\pi/q$ converge to $1/\lambda$, or can a different encoding improve the coefficient?

\appendix
\section{A finite list bound from one moment}\label{sec:single}
For some families a single cap and a single moment order already control the list size. This appendix gives a finite estimate in the setting of Definition~\ref{def:onerow}. Write $N=2^D$, let $K$ bound the number of targets in each final list, and use the mean square bias bound $\nu$ of Section~\ref{sec:variance}.

\begin{lem}[One truncation level]\label{lem:transfer}
Let $m\ge1$, $j\ge2$ an integer, $0<\eps<1$, $L>0$, $T=2^L$ and $h=2L+\log(m/\eps)$. If $m2^j\nu(h)\le1$, then
\begin{equation}
 \Pr[\theta\text{ lies in the output list}]
 \le \eps+KT/N+2\mathrm e\,m2^b T(1+m2^j)T^{-j}.
 \label{eq:transfer}
\end{equation}
\end{lem}
\begin{proof}
Fix the coins. In the reference experiment of Section~\ref{sec:merge} remove true entries above $T/N$ at every layer. Each retained parent has total mass at most $T$. Since a likelihood is at most two, the total arriving mass at a child is at most $2T$. Fix a vertex whose removed set $E$ has mass $\beta>\eps/m$. Put $a=\beta/T$. The initial mass $|E|/N$ is at most $a$. We use this same $E$ throughout the calculation.

At a parent $w$ use the quantities $M=q_w(E)$ and $Z$ of Section~\ref{sec:variance}. When $M\ge a$, the normalized distribution on $E$ has maximum atom at most $T/(Na)\le2^h/N$. Hence $W=Z/M-1$ satisfies $\E_R W=0$, $|W|\le1$ and $\E_R W^2\le\nu(h)$.

When $M\ge a$, expand $(1+W)^j$. The linear term averages to zero and $|W|^i\le W^2$ for every $i\ge2$, giving $\E_R Z^j\le(1+2^j\nu(h))M^j$. When $M<a$ use $Z^j\le(2a)^j$. The first bound controls growth of the moment and the second accounts for small parents.

Let $A_i=\sum_{w\text{ at layer }i}\rho_w r_w(E)^j$. Equation~\eqref{eq:jensen} for the $j$th power, followed by $q_w(E)\le r_w(E)$, gives
\[
 A_i\le (1+2^j\nu(h))A_{i-1}+(2a)^j,\qquad A_0\le a^j .
\]
For $i\le m$ we have $(1+2^j\nu(h))^i\le\exp(m2^j\nu(h))\le\mathrm e$. Iteration gives $A_i\le\mathrm e(1+m2^j)a^j$. The contribution of the chosen vertex to this sum is $\rho_v\beta^j$. Since $a/\beta=1/T$, it follows that $\rho_v\le\mathrm e(1+m2^j)T^{-j}$.

Each such vertex costs at most $2T\rho_v$ in true probability. There are at most $m2^b$ of them. At each layer all other vertices together cost at most $\eps/m$, by averaging with the reference probabilities. The surviving list covers at most $KT/N$. Adding these contributions and averaging over the coins proves~\eqref{eq:transfer}.
\end{proof}

For example, under the assumptions of Theorem~\ref{th:failure} set $\eps=2^{-L}$, $j=\ff{\Delta/4}$ and $h=3L+\log m$. Then $m2^j\nu(h)\le(n+1)2^{-\Delta/2}\le1$ by the same choice of $\lambda_r$. Enlarge $C_r$ if necessary to make $Lj\ge4\max(D,b)$. The logarithm of the last term in~\eqref{eq:transfer} is at most $b+L+2n+j+O(1)-Lj\le-L$. This recovers the list bound with the factor three in Theorem~\ref{th:failure}.

\section{Parity with several examples per update}\label{sec:likelihood}
\subsection{Where memory is measured}\label{sec:blocks-intro}
The results in the body measure memory after every example. Here we allow the learner to use several fresh examples together before writing its next record. Call these examples a \emph{block}. The learner may hold the whole block during an update. At the end it loses everything except the saved state.

For example, one block of $d+2$ clean rows usually suffices. For a fixed nonzero $v\in\FF^d$ the probability that every row is orthogonal to $v$ is $2^{-(d+2)}$. A union bound over the $2^d-1$ possible nonzero kernel vectors shows that the matrix has full column rank with probability greater than $3/4$. On that event the learner can solve for the target during one update and save just the answer.

\subsection{The block model}\label{sec:blockmodel}

In this appendix and Appendix~\ref{sec:finite}, $m$ counts blocks. Fix nonnegative row counts $t_1,\ldots,t_m$ before drawing the data. In block $i$ the learner receives $O_i=(A_i,Y_i)$, where $A_i$ is a uniform binary $t_i$-by-$d$ matrix and $Y_i=A_i X+e_i$. The matrices are mutually independent and independent of $X$. The error vectors are independent across blocks and independent of the matrices and target. Write $\nu_i(e)=\Pr(e_i=e)$ for $e\in\FF^{t_i}$. Errors within a block may be dependent.

Call the saved state before a block its \emph{entering word}. The next word is a function of the entering word, the whole block, the public time and the independent coins. Every data-dependent quantity still accessible at the next layer is part of that word. We fix the coins and schedule at the outset and average at the end, as in Section~\ref{sec:model}. This also covers a tape whose same entries are read at several updates.

\subsection{Likelihood ratios for a block}\label{sec:lr}
In these appendices $N=2^d$. We use $x$ for a candidate string, $A$ for the matrix of inputs and $Y$ for the vector of labels. The reference law $R_i$ makes $A$ and $Y$ independent and uniform.

\begin{defn}[Likelihood ratio]\label{def:lr}
Given $X=x$, the probability of an observation $(A,Y)$ divided by its probability under $R_i$ is the \emph{likelihood ratio}
\[
 f_x(A,Y)=2^{t_i}\,\nu_i(Y-Ax).
\]
\end{defn}

Indeed, the matrix has the same probability under the two laws. Conditional on it, the labels have real probability $\nu_i(Y-Ax)$ and reference probability $2^{-t_i}$. The largest possible ratio is $K_i=2^{t_i}\max_e\nu_i(e)$. It equals $2^{t_i}$ for a clean block, and equals $2(1-p)$ for one row at flip rate $p$.

Under $R_i$ the difference $Y-Ax$ is uniform on $\FF^{t_i}$, so $\E_{R_i}f_x=1$ and $0\le f_x\le K_i$. Given $X=x$, independence across blocks makes the likelihood ratio of a prefix of observations the product $\prod_{i\le t}f_{i,x}(O_i)$, with the block index now explicit. A zero factor excludes that prefix for $x$.

We use a polynomial in two nonnegative arguments to record the higher moments. For integers $k\ge1$ put
\[
 P_k(u,v)=u\prod_{h=0}^{k-2}(u+2^h v),
\]
with the convention that an empty product equals one. Thus $P_1(u,v)=u$, $P_2(u,v)=u(u+v)$, and $P_k(u,0)=u^k$.

\subsection{One block}\label{sec:one}

Consider a weighted sum $\sum_x w_xf_x$ of likelihood ratios with nonnegative weights $w_x$. Write $M=\sum_xw_x$ for the total weight and $C=\max_xw_x$ for the largest weight. The mean of the sum is $M$. We bound its higher moments in terms of $M$, $C$ and the ceiling $K_i$.

Call the vector $(1,x)\in\FF^{d+1}$ the \emph{lift} of $x$, and call $Y-Ax$ the \emph{residual} of $x$. The initial one in the lift lets us write the residual as $[Y\mid -A](1,x)^{\mathsf T}$.

Under $R_i$ the rows of $[Y\mid-A]$ are independent uniform vectors. For distinct $x,x'$ the lifts $(1,x),(1,x')$ are linearly independent. Taking their two inner products with a uniform row gives two independent fair bits, since the map onto $\FF^2$ has equal-sized fibers. Applying this to every row gives independent uniform residuals. The same argument applies to any linearly independent collection of lifts.

The second moment shows why a bound on the largest likelihood is useful. Let $\eta_i=\E_{R_i}[f_x^2]$, which is the same for all $x$. Only pairs with equal indices contribute to the excess over $M^2$, and $f_x^2\le K_if_x$ gives $\eta_i\le K_i$. Since $\sum_xw_x^2\le CM$,
\begin{equation}\label{eq:second}
 \E_{R_i}\Big(\sum_x w_x f_x\Big)^2
 =M^2+(\eta_i-1)\sum_x w_x^2
 \le M^2+(K_i-1)CM.
\end{equation}
In higher moments a new index can also create a linear dependence among the lifted vectors. Counting these possibilities gives the factors $2^h$ in $P_k$.

\begin{lem}[One block]\label{lem:one}
Let $w_x$ be nonnegative weights of sum $M$ and maximum $C$, and let $c_i\ge K_i-1$. Then for every integer $k\ge1$,
\[
 \E_{R_i}\Big(\sum_x w_x f_x\Big)^k\le P_k(M,Cc_i).
\]
\end{lem}
\begin{proof}
Expand a power by choosing one target in each factor. For an ordered tuple of $r\ge1$ targets define $F(x_1,\ldots,x_r)=\E_{R_i}\big[\prod_{s=1}^r f_{x_s}\big]$. Repeated targets are allowed. With $G_r=\big(\sum_xw_xf_x\big)^r$ we have
\[
 \E_{R_i}[G_r]=\sum_{x_1,\ldots,x_r}\Big(\prod_{s=1}^r w_{x_s}\Big)F(x_1,\ldots,x_r).
\]
We show that for every fixed tuple $(x_1,\ldots,x_r)$ with $r\ge1$,
\begin{equation}\label{eq:one-step}
 \sum_x w_x\,F(x_1,\ldots,x_r,x)\le\big(M+2^{r-1}Cc_i\big)\,F(x_1,\ldots,x_r).
\end{equation}
Multiplying \eqref{eq:one-step} by $\prod_{s=1}^r w_{x_s}$ and summing over all tuples of length $r$ gives $\E[G_{r+1}]\le(M+2^{r-1}Cc_i)\,\E[G_r]$. Since $\E[G_1]=M$, induction over $r=1,\ldots,k-1$ gives $\E[G_k]\le M\prod_{r=1}^{k-1}(M+2^{r-1}Cc_i)=P_k(M,Cc_i)$.

To prove~\eqref{eq:one-step}, condition on the residuals associated with a basis chosen from the $r$ lifts. These determine the residuals of the entire tuple. If $(1,x)$ is outside their span, adding it to the basis preserves independence. Its residual is therefore uniform even after conditioning, so $f_x$ has conditional mean one.

If the span has dimension $s\le r$, exactly $2^{s-1}$ vectors in it have first coordinate one. Indeed, adding any one lift pairs each vector of first coordinate zero with one of first coordinate one. At most $2^{r-1}$ targets can therefore have conditional mean above one. Each has weight at most $C$ and likelihood at most $K_i$. Thus
\[
 \sum_x w_x\,\E\big[f_x\mid\text{residuals of }x_1,\ldots,x_r\big]
 \le M+2^{r-1}C(K_i-1)\le M+2^{r-1}Cc_i .
\]
The factor $\prod_{s=1}^r f_{x_s}$ is nonnegative and determined by the conditioned residuals. Multiply the bound by this factor and take expectations. This gives \eqref{eq:one-step}.
\end{proof}

\begin{remark}[Connection with linear hashing]\label{rem:hashing}
For a clean block with $t_i\ge1$ and $M>0$, there is another way to obtain this estimate. A linear map assigns each vector, called a key, to one of $J=2^{t_i}$ possible outputs, called bins. Apply the fixed-bin estimate of Saks, Srinivasan and Valieva~\cite[version~2, Theorem~4.2]{ssv} to the random map $[Y\mid-A]$. Independently of the map draw $k$ keys $(1,x)$ with probabilities $w_x/M$. Their indices are distinct but their values may repeat. A key lands in bin zero exactly when $f_x=J$. Conditional on the map the probability that all keys land there is
\[
 \left(\frac{\sum_x w_x f_x}{JM}\right)^k .
\]
Take the number of keys, the load threshold and the order of the product moment all equal to $k$ in their theorem. The event of load at least $k$ at zero is then precisely the event above. In a uniform ordering of the indices, even conditional on that ordering and the first $j$ values, the next key hits their span with probability at most $\min(1,2^{j-1}C/M)$. This uses the lift count from Lemma~\ref{lem:one}. The parameters $\rho_j$ of the hashing theorem may therefore be taken as $\min(2^{-j},C/(2M))$. Multiplying the fixed-bin bound by $(JM)^k$ gives
\[
 \E_{R_i}\Big(\sum_xw_xf_x\Big)^k
 \le M^k\prod_{j=1}^{k-1}\Big(1+(J-1)\min\big(1,2^{j-1}C/M\big)\Big)
 \le P_k\big(M,C(J-1)\big).
\]
Averaging the clean estimate over translations of the labels would keep the cost $J-1$. Lemma~\ref{lem:one} uses the smaller cost $K_i-1$ when noise reduces the maximum likelihood.

\end{remark}

For block observations the reference arrays of Section~\ref{sec:merge} obey
\begin{equation}\label{eq:blockmerge}
 r_z(x)=\sum_{(v,o)\to z}
 \frac{\rho_v R_i(o)}{\rho_z}\,q_v(x)f_x(o)
 \qquad\text{for a child }z\text{ at layer }i.
\end{equation}

The derivation is the same as for~\eqref{eq:merge} because a whole block is independent of earlier observations conditional on the target. The entries within its error vector can be dependent.

\subsection{From one block to an interval}\label{sec:interval}

Fix a target set $E$. At the start we need a bound $a$ on its \emph{total} mass at each vertex. During the interval we need a bound $T/N$ on the mass of each \emph{individual} target at a parent. Keeping these bounds separate lets us add the block costs. We estimate the mass on arrival at the end of the interval, so we can use the result to pay for the next deletion.

\begin{lem}[Interval moment]\label{lem:interval}
Fix a deterministic $E\subseteq\FF^d$, integers $0\le u<t\le m$ defining the interval $(u,t]$, and costs $c_i\ge K_i-1$. Suppose that $q_v(E)\le a$ at every state $v$ at time $u$ and that $q_v(x)\le T/N$ at every parent $v$ at times $u,\ldots,t-1$. Then for every positive integer $k$,
\begin{equation}\label{eq:interval}
 \sum_{z\ {\rm at}\ t}\rho_z\, r_z(E)^k
 \le P_k\left(a,\frac{T}{N}\sum_{u<i\le t} c_i\right).
\end{equation}
The sum runs over the states $z$ at time $t$, and $r_z$ is the array on arrival, before any deletion at time $t$.
\end{lem}
\begin{proof}
\emph{One block.}
For block $i$ put $v_i=Tc_i/N$. Write $w$ for a parent and $z$ for a child. Summing~\eqref{eq:blockmerge} over $x\in E$ gives
\[
 r_z(E)=\sum_{(w,o)\to z}\frac{\rho_wR_i(o)}{\rho_z}\Big(\sum_{x\in E}q_w(x)f_x(o)\Big).
\]
The function $s\mapsto s^h$ is convex on $[0,\infty)$ for $h\ge1$, and the weights $\rho_wR_i(o)/\rho_z$ sum to one. Jensen's inequality therefore gives, for every $1\le h\le k$,
\begin{align*}
 \sum_z\rho_z r_z(E)^h
 &\le \sum_z\sum_{(w,o)\to z}\rho_wR_i(o)
     \left(\sum_{x\in E}q_w(x)f_x(o)\right)^h \\
 &=\sum_w\rho_w\,\E_{o\sim R_i}
     \left(\sum_{x\in E}q_w(x)f_x(o)\right)^h \\
 &\le \sum_w\rho_w\, P_h\big(q_w(E),v_i\big).
\end{align*}
The factor $\rho_z$ cancels the denominator of the incoming weight. The sum then counts each $(w,o)$ once. Apply Lemma~\ref{lem:one} at each parent to $q_w\ind_E$, whose sum is $q_w(E)$ and maximum at most $T/N$, to obtain the last line.

\emph{Induction over the blocks.}
Let $s_i=\sum_{u<r\le i}v_r$ for $u\le i\le t$, so that $s_u=0$. We show by induction on $i$ that after the deletions at time $i$,
\begin{equation}\label{eq:induct}
 \sum_w\rho_w\,q_w(E)^h\le P_h(a,s_i)\qquad\text{for all }1\le h\le k .
\end{equation}
All orders $1,\ldots,k$ are bounded together, because the bound for one order at the next time uses the bounds for the lower orders. At time $u$ the hypothesis $q_w(E)\le a$ gives moments at most $a^h=P_h(a,0)$, which is \eqref{eq:induct} for $i=u$.

For the inductive step, expand
\[
 P_h(q,v_i)=\sum_{I\subseteq\{0,\ldots,h-2\}}
 \Big(\prod_{r\in I}2^r v_i\Big)q^{h-|I|}.
\]
The initial factor $q$ is present in every term. In particular, $h-|I|\ge1$ even when $I$ is the whole index set. By the induction hypothesis, averaging the term indexed by $I$ over parents with weights $\rho_w$ gives at most
\begin{equation}\label{eq:contrib}
 \Big(\prod_{r\in I}2^r v_i\Big)\,P_{h-|I|}(a,s_{i-1}).
\end{equation}
For the full set $I$ this uses $P_1(a,s_{i-1})=a$. The first moment is bounded after averaging, even though a single $q_w(E)$ may exceed one.

Compare with $P_h(a,s_{i-1}+v_i)=a\prod_{r=0}^{h-2}(a+2^rs_{i-1}+2^rv_i)$. Expand it in the same way, and select the term in which $2^rv_i$ is chosen exactly for $r\in I$. That term equals
\[
 \Big(\prod_{r\in I}2^rv_i\Big)\; a\!\!\prod_{r\notin I}(a+2^rs_{i-1}).
\]
Write the indices outside $I$ in increasing order as $r_1<\cdots<r_{h-1-|I|}$. Since these are distinct elements of $\{0,\ldots,h-2\}$, we have $r_j\ge j-1$, so term by term $a+2^{r_j}s_{i-1}\ge a+2^{j-1}s_{i-1}$. Hence
\[
 a\!\!\prod_{r\notin I}(a+2^rs_{i-1})
 \;\ge\; a\prod_{j=1}^{h-1-|I|}\bigl(a+2^{j-1}s_{i-1}\bigr)
 \;=\;P_{h-|I|}(a,s_{i-1}),
\]
which dominates \eqref{eq:contrib}. This includes the empty product when no index remains. Summing over $I$ and using the one-block estimate gives the arrival bound $\sum_z\rho_zr_z(E)^h\le P_h(a,s_{i-1}+v_i)=P_h(a,s_i)$.

The first strict improvement in this expansion can already occur at order three. At order two the bound is $a^2+as_{i-1}+v_ia=P_2(a,s_{i-1}+v_i)$. At order three the lower moments give
\[
 P_3(a,s_{i-1})+3v_iP_2(a,s_{i-1})+2v_i^2P_1(a,s_{i-1})
 = P_3(a,s_{i-1}+v_i)-a\,s_{i-1}v_i .
\]
Here the first and second moments control the two cross terms.

Deletion decreases every nonnegative moment. The arrival estimate thus gives the induction hypothesis for the next block. At the final time $t$ we keep the estimate before deletion, as required in~\eqref{eq:interval}.
\end{proof}

We will also use a varying cap. If the bound on each parent entry for block $i$ is $T_{i-1}/N$, take $v_i=T_{i-1}c_i/N$ in the same induction. The second argument of $P_k$ in~\eqref{eq:interval} becomes $N^{-1}\sum_{u<i\le t}T_{i-1}c_i$.

\subsection{Bounding the mass removed at one time}\label{sec:layer-moment}
A large value of $r_z(E)$ at a vertex of very small reference probability need not cost much in the true experiment. We therefore keep both factors in the product $\rho_z r_z(E)$ until we sum over the layer. The order of the moment used to estimate $\rho_z$ can depend on the size of the other factor.

\begin{lem}[Loss at one layer]\label{lem:layer-loss}
Consider a program of width at most $2^b$ and an interval $(u,t]$ as in Lemma~\ref{lem:interval}. Write $2^{a_i}/N$ for the cap after time $i$, with $a_0=0$, and remove at $t$ the entries exceeding $2^{a_t}/N$. Put
\[
 s=\frac1N\sum_{u<i\le t}2^{a_{i-1}}c_i .
\]
If $a_t-a_u\ge k$ for a positive integer $k$ with $k^2\le2b$, the true probability removed at time $t$ is at most
\begin{equation}\label{eq:layer-loss}
                   32s\,2^{b/k+k/2}.
\end{equation}
\end{lem}
\begin{proof}
At a vertex $v$ let $E$ be the set removed there and $\beta_v=r_v(E)$. We fix $v$ before choosing the moment order. The set $E$ and its mass are then deterministic, and the interval estimate applies to this same set at every state of the interval. Take $\beta=\beta_v>0$. Since $|E|\le N\beta 2^{-a_t}$, the mass of this same set at each starting vertex is at most $2^{-k}\beta$. For every integer $j\ge1$, retaining the term for $v$ in~\eqref{eq:interval} and dividing by $\beta^j$ gives
\begin{equation}\label{eq:one-vertex}
 \rho_v\le 2^{-k}\prod_{i=0}^{j-2}\big(2^{-k}+2^i s/\beta\big).
\end{equation}
The bound in~\eqref{eq:one-vertex} holds for any positive real jump $k$. We use $k^2\le2b$ only when summing over vertices. If $s=0$, letting $j$ grow excludes any positive removal at a vertex of positive reference probability.

Suppose $s>0$ and $\beta\ge2^ks$. Set $D'=\log(\beta/s)$ and $j=\ff{D'}\ge k$. For integral $k$ we have
\begin{align}
 \rho_v
 &\le 2^{-kj}\prod_{i=0}^{j-2}(1+2^{k+i-j}) \notag\\
 &\le \mathrm e^3\,2^{-kj+(k-1)(k-2)/2}
 \le 30\,2^{-kD'+k^2/2}.\label{eq:vertex-rounded}
\end{align}
Indeed, the positive exponents in the product sum to $(k-1)(k-2)/2$. After extracting their powers of two the remaining factors have product at most $\exp(\sum_{l\in\mathbb Z}2^{-|l|})=\mathrm e^3$. Rounding $D'$ down costs less than $k$ in the exponent, and $k+(k-1)(k-2)/2-k^2/2=1-k/2\le1/2$. This gives the last bound since $\mathrm e^3\sqrt2<30$, including the case $j=k=1$.

Let $\mathcal V$ consist of the vertices with $\beta_v\ge2^ks$. By~\eqref{eq:vertex-rounded}, $\rho_v\beta_v^k\le30\,2^{k^2/2}s^k$ on $\mathcal V$. Using $\sum_v\rho_v=1$ and H\"older's inequality gives
\[
 \sum_{v\in\mathcal V}\rho_v\beta_v
 \le\left(\sum_{v\in\mathcal V}\rho_v\beta_v^k\right)^{1/k}
 \le 30^{1/k}s\,2^{b/k+k/2}.
\]
For $k=1$ the first step is equality. All other vertices together cost at most $2^ks$. Since $k^2\le2b$ gives $k\le b/k+k/2$, the two bounds imply~\eqref{eq:layer-loss}.
\end{proof}

\section{A finite bound for unequal blocks}\label{sec:finite}
A block with many rows may contribute much more to the moment estimate than a single row. We place checkpoints according to accumulated cost. The same choice of intervals gives two finite bounds. Theorem~\ref{thm:grid} uses one prescribed moment order, while Proposition~\ref{prop:weighted-loss} uses the mass removed at each vertex to choose the order.

\subsection{Costs and parameters}\label{sec:params}

Throughout this section assume $m\ge1$ and take costs
\[
 c_i\ge\max(1,K_i-1),\qquad W=\sum_{i=1}^m c_i .
\]
The condition $c_i\ge K_i-1$ is enough for the moment estimate. Requiring $c_i\ge1$ as well ensures $W\ge m$ and makes the accumulated cost strictly increasing. One clean row costs one. Choosing $c_i=K_i$ is also convenient and increases the minimum admissible cost by at most a factor of two.

As in Section~\ref{sec:grids}, $H$ is the number of levels and $B$ sets the number of tests, at most $B^\ell$ at level $\ell$. In the first estimate we choose a common moment order $j$ and multiply the cap by $F=2^L$ from one level to the next. We allocate a total probability $\eps$ to vertices where little mass is removed.

\head{Why several levels.}
The budget~\eqref{eq:budget} below must allow for both $\log W$ and $\log B$. With one level we need $B\ge m$. For clean one-row observations at $m=\ff{2^{d/2}}$ these two terms alone cost $2\log m=d-o(1)$, leaving no room for positive $j$ and $L$. With $H$ levels we may take $B=\cc{m^{1/H}}$ instead. At a fixed exponent $\kappa$ the same two terms then cost $(\kappa+\kappa/H)d+O(1)$. Increasing $H$ can leave a positive fraction of $d$ for the moment estimate even when $\kappa$ is close to one.

\subsection{The finite bound}

\begin{thm}[Finite bound]\label{thm:grid}
Let $H,B,j,L$ be positive integers with $B^H\ge m$ and $j>L$, and let $0<\eps<1$. Assume
\begin{equation}\label{eq:budget}
 j+HL+\log B+\log(H/\eps)\le d-\log W .
\end{equation}
Then, with
\[
 G=jL-\frac{(L-1)(L-2)}2,
\]
the probability of exact recovery for a deterministic block program of width at most $2^b$ is at most
\begin{equation}\label{eq:bound}
 \eps+2^{L-d}+e^3m\,2^{b+d-G}.
\end{equation}
\end{thm}

For a final list of at most $K$ answers one may replace $2^{L-d}$ by $K2^{L-d}$. Only the count in the last step of the proof changes.

\begin{proof}
\emph{Overview.}
A pair consisting of a target and a path can be removed at most once. At vertex $v$ write $\beta_v$ for the sum of the removed entries, so the loss is $\rho_v\beta_v$. We will bound this product in two ways. At vertices with small $\beta_v$ it suffices to sum the reference probabilities. For larger $\beta_v$ we need the interval moment estimate. The middle term of~\eqref{eq:bound} accounts for paths that survive to the decoder.

\emph{Step 1. Construct the nested grids.}
Write $C_t=\sum_{i\le t}c_i$ for the accumulated cost, with $C_0=0$, so that $C_m=W$. The grid $G_0$ is $\{0\}$ and the finest grid $G_H$ is $\{0,1,\ldots,m\}$. Each intermediate grid $G_\ell$, for $1\le\ell<H$, consists of zero and of the first time at which $C_t$ reaches or crosses each positive multiple of $W/B^\ell$ that is at most $W$. In symbols,
\[
 G_\ell=\{0\}\cup\Big\{\,\min\{t\ge1:C_t\ge kW/B^\ell\}\ :\ 1\le k\le B^\ell,\ kW/B^\ell\le W\Big\},
\]
with repetitions removed. Every multiple of $W/B^{\ell-1}$ is a multiple of $W/B^\ell$, so the grids satisfy $G_0\subseteq G_1\subseteq\cdots\subseteq G_H$. Each $G_\ell$ has at most $B^\ell$ positive times. Each positive time $t$ is assigned to its \emph{level}
\[
 \ell(t)=\min\{\ell: t\in G_\ell\},
\]
so that at most $B^\ell$ times have level $\ell$. Since the costs are positive, $C_t<W$ for $t<m$, so the time $m$ is the first crossing of $W$ and has level one. For $H=1$ the nesting uses $m\le B$ directly.

For a time $t$ of level $\ell$, let $u(t)$ be the largest time in $G_{\ell-1}$ strictly before $t$. Then
\begin{equation}\label{eq:cross}
 C_t-C_{u(t)}\le W/B^{\ell-1}.
\end{equation}
For $\ell=1$ this is $C_t\le W$. For $\ell\ge2$, suppose that $C_t-C_{u(t)}>W/B^{\ell-1}$. The smallest multiple of $W/B^{\ell-1}$ that is strictly above $C_{u(t)}$ is at most $C_{u(t)}+W/B^{\ell-1}<C_t\le W$. Its first crossing time $t'$ lies in $(u(t),t]$ and belongs to $G_{\ell-1}$. If $t'<t$ this contradicts the choice of $u(t)$, and if $t'=t$ it contradicts that $t$ has level $\ell$. Thus a single very large block creates a boundary of its own at the coarser level.

\begin{table}[!ht]
\centering
\small
\begin{tabular}{@{}lrrrrrrrr@{}}
\toprule
Time $t$ & 1 & 2 & 3 & 4 & 5 & 6 & 7 & 8 \\
\midrule
Cost $c_t$ & 1 & 1 & 7 & 1 & 1 & 1 & 3 & 1 \\
Accumulated cost $C_t$ & 1 & 2 & 9 & 10 & 11 & 12 & 15 & 16 \\
Level $\ell(t)$ & 3 & 3 & 1 & 3 & 3 & 2 & 3 & 1 \\
Starting time $u(t)$ & 0 & 0 & 0 & 3 & 3 & 3 & 6 & 0 \\
Interval cost $C_t-C_{u(t)}$ & 1 & 2 & 9 & 1 & 2 & 3 & 3 & 16 \\
\bottomrule
\end{tabular}
\caption{The grids of Theorem~\ref{thm:grid} for $m=8$, $H=3$ and $B=2$, with clean blocks of three rows at time $3$, two rows at time $7$ and one row otherwise. The cost of a clean block of $t$ rows is $2^t-1$, so $W=16$.}
\label{tab:grids}
\end{table}

\emph{An example with unequal blocks.}
In Table~\ref{tab:grids} the thresholds of level one, $8$ and $16$, are first reached at times $3$ and $8$. The four thresholds of level two are reached at $3,3,6,8$. The jump at time $3$ thus crosses two thresholds of level two but incurs just one test, at level one. The test at time $6$ starts at time $3$, the preceding boundary of level one. Times $4$ and $5$ have the looser cap of level three.

\emph{Step 2. Decide which entries to delete.}
Put
\[
 F=2^L,\qquad T=F^H=2^{HL}.
\]
At each arrival state $v$ whose time has level $\ell$, delete every coordinate in
\[
 E_v=\{x:r_v(x)>F^\ell/N\},
 \qquad \beta_v=r_v(E_v).
\]
Thus the caps grow by the factor $F$ from one level to the next. The real probability removed at $v$ is $\rho_v\beta_v$. After the deletion every entry at $v$ is at most $F^\ell/N\le T/N$. Call $v$ \emph{small} if $\beta_v\le\eps/(HB^\ell)$ and \emph{exceptional} otherwise.

\emph{Step 3. Sum the losses at small vertices.}
At any layer, the reference masses of the vertices sum to one. Hence the losses of the small vertices of level $\ell$ in that layer sum to at most $\eps/(HB^\ell)$. There are at most $B^\ell$ layers at level $\ell$. Summing over these layers and then over the levels gives at most
\[
 \sum_{\ell=1}^H B^\ell\,\frac{\eps}{HB^\ell}=\eps .
\]
This accounts for the first term of~\eqref{eq:bound}.

\emph{Step 4. Bound the reference probability of one exceptional vertex.}
Fix an exceptional vertex $v$ at time $t$ of level $\ell$. Write $\beta=\beta_v$ and $u=u(t)$. The program and the observation laws determine $E_v$ recursively. Test $E_v$ throughout $(u,t]$, using the same set even on paths that end elsewhere.

Each member of $E_v$ contributes more than $F^\ell/N$ to $\beta$, so $|E_v|\le N\beta/F^\ell$. At time $u$ every surviving entry has size at most $F^{\ell-1}/N$, including the initial $1/N$ when $u=0$, because $u$ belongs to $G_{\ell-1}$ and so has level at most $\ell-1$. Every start state $w$ therefore satisfies
\[
 q_w(E_v)\le |E_v|\,F^{\ell-1}/N\le\beta/F .
\]
Starting the test at the finer neighbours of $t$ instead would lose the factor $1/F$. In the example, the threshold at time $3$ is $F/N$ and the threshold at time $6$ is $F^2/N$. Starting the test at time $5$ would give only the cap $F^3/N$.

The second argument of the polynomial in Lemma~\ref{lem:interval} is the interval cost multiplied by $T/N$. Combining \eqref{eq:cross}, the lower bound $\beta>\eps/(HB^\ell)$ and the budget~\eqref{eq:budget} gives
\[
 \frac{T(C_t-C_u)}{N\beta}
 \le \frac{T}{N}\,\frac{W}{B^{\ell-1}}\,\frac{HB^\ell}{\eps}
 =\frac{TWHB}{N\eps}
 \le 2^{-j}.
\]
Passing to the next finer level multiplies the allowed number of tests by $B$ and divides the bound on the interval cost by the same factor. Only one factor $B$ survives, independently of the level. This is why the same moment order $j$ can be used at every level.

Apply~\eqref{eq:one-vertex} with jump $L$, order $j$ and $s\le T(C_t-C_u)/N$. The preceding estimate gives $s/\beta\le2^{-j}$. Hence
\begin{equation}\label{eq:rare}
 \rho_v\le2^{-Lj}\prod_{r=0}^{j-2}\bigl(1+2^{L+r-j}\bigr)\le e^3\,2^{-G}.
\end{equation}
As in~\eqref{eq:vertex-rounded}, the positive exponents $L+r-j$ sum to $(L-1)(L-2)/2$ and the remaining product is at most $\mathrm e^3$. Here the order $j$ is fixed, so there is no rounding loss.

\emph{Step 5. Bound the real loss.}
A reference probability need not dominate the deleted real probability. For example, the event that a two-row matrix and both its labels vanish has likelihood ratio four for clean data, and a vertex reached exactly on this event, before any trimming, has arrival density four. In general, for every incoming pair $(w,o)$ at a time $t$, every likelihood is at most $K_t$ and the array $q_w$ has $N$ entries of size at most $T/N$, so $\sum_xq_w(x)f_x(o)\le K_tT$. Since $r_v(\FF^d)$ is a convex combination of these sums,
\[
 \beta_v\le r_v(\FF^d)\le TK_t\le T(1+c_t)\le 2TW\le2^d,
\]
where the last step follows from $HL+1+\log W\le d$. This holds by~\eqref{eq:budget} since $j\ge1$, $\log B\ge0$ and $\log(H/\eps)>0$. There are at most $m$ layers and at most $2^b$ vertices per layer to charge. The total real probability deleted at exceptional vertices is therefore at most $e^3m2^{b+d-G}$, the last term of~\eqref{eq:bound}.

\emph{Step 6. Count surviving correct guesses.}
At $m$ the cap is $F/N$ because $m$ has level one. For each final vertex $z$ with guess $\widehat x(z)$ the live success probability there is $\rho_zq_z(\widehat x(z))\le\rho_zF/N$. Summing gives $F/N=2^{L-d}$, or $KF/N$ for lists. This accounts for the middle term of~\eqref{eq:bound}.
\end{proof}

\begin{remark}[A sharper estimate of the exceptional loss]\label{rem:sharper}
At any one layer, apply Lemma~\ref{lem:interval} from time zero with $E=\FF^d$ and $a=1$. It gives $\sum_v\rho_v r_v(\FF^d)^j\le P_j(1,TW/N)\le e^{1/2}$, since $\ln P_j(1,TW/N)\le(2^{j-1}-1)TW/N<1/2$ by~\eqref{eq:budget}. Let $S$ be the exceptional vertices at that layer. By~\eqref{eq:rare}, $\sum_{v\in S}\rho_v\le e^3 2^{b-G}$. H\"older's inequality now gives
\[
 \sum_{v\in S}\rho_v\beta_v
 \le\left(\sum_{v\in S}\rho_v\beta_v^j\right)^{1/j}
      \left(\sum_{v\in S}\rho_v\right)^{1-1/j}
 \le e^{1/(2j)}\left(e^3 2^{b-G}\right)^{1-1/j}.
\]
Multiplying by $m$ gives an alternative to the last term of~\eqref{eq:bound}. The simpler estimate in the theorem suffices below.

\end{remark}

\subsection{Parameters and consequences}\label{sec:consequences}

To maximize the leading term of $G$ under~\eqref{eq:budget}, put
\[
 B=\cc{m^{1/H}},\qquad D_*=d-\log W-\log B-\log(H/\eps),
\]
so that $B^H\ge m$ and $D_*$ is the room left by the budget. If $D_*\ge2H+1$, choose
\[
 L=\ff{D_* /(2H+1)},\qquad j=\ff{D_*}-HL .
\]
Write $D_*=L(2H+1)+\sigma$ with $0\le\sigma<2H+1$. Then $L\ge1$ and $j=L(H+1)+\ff\sigma>L$. Also $j+HL=\ff{D_*}$, as required in~\eqref{eq:budget}.

\emph{The gain.}
Completing the square gives
\begin{equation}\label{eq:round}
 G=jL-\frac{(L-1)(L-2)}2
 \ge LD_*-(H+\tfrac12)L^2+\tfrac L2-1
 \ge \frac{D_*^2}{4H+2}-H-1 .
\end{equation}
More precisely, with $\{D_*\}=D_*-\ff{D_*}$ the exact remainder is
\[
 G-\frac{D_*^2}{4H+2}
 =-(H+\tfrac12)\Big(L-\frac{D_*}{2H+1}\Big)^2+(\tfrac32-\{D_*\})L-1 .
\]
The square costs at most $H+\tfrac12$, because $|L-D_*/(2H+1)|<1$, and the last two terms are at least $-\tfrac12$.

For one-row blocks $W=m$ is allowed at every noise rate. At $m\le2^{\kappa d}$ and $\eps=2^{-\xi d}$ we have $D_*\ge(1-\kappa-\kappa/H-\xi)d-O_H(1)$. For a fixed $H$ making the coefficient positive,~\eqref{eq:round} yields the same leading quadratic estimate as in Section~\ref{sec:parity}. In particular $H=3$ at $\kappa=1/2$ again gives every memory coefficient strictly below $1/126$ by choosing $\xi>0$ sufficiently small. Thus the block argument also gives a separate proof of Theorem~\ref{thm:main}(a).

\head{An application to blocks of linear size.}
Suppose that each block contains between one and $\ff{d/4}$ fresh rows and that there are at most $\ff{2^{d/2}}$ blocks. Computation within a block is unrestricted. For clean blocks $K_i=2^{t_i}$, and independent error vectors as in Section~\ref{sec:blockmodel} can only reduce this bound. Take $c_i=\max(1,2^{t_i}-1)$, so that
\[
 W\le\ff{2^{d/2}}\cdot2^{d/4}\le2^{3d/4}.
\]
With $H=4$, $B=\cc{m^{1/4}}$ and $\eps=2^{-\xi d}$ for a fixed $0<\xi<1/8$, we have $\log B\le d/8+1$ and hence
\[
 D_*\ge(1/8-\xi)d-O(1),\qquad
 G\ge\frac{(1/8-\xi)^2}{18}d^2-O(d).
\]
Here $4H+2=18$. For any fixed $c<1/1152$ we may choose $\xi$ small enough that $G-b-\log m-d=\Omega(d^2)$, so \eqref{eq:bound} is exponentially small for $b\le cd^2$, with $L\le d/3$. The constant $1/1152$ equals $(1/8)^2/18$. Thus even a block containing a quarter of the target dimension's worth of equations cannot avoid quadratic saved memory at this horizon. This is a sufficient bound, not an optimal coefficient. The example uses fresh blocks, not replayed rows.

\subsection{When the sample exponent approaches the dimension}\label{sec:moving}
If $d-\log W$ is small compared with $d$, the factor $2^d$ in the last term of~\eqref{eq:bound} can matter. Lemma~\ref{lem:layer-loss} avoids that factor by estimating the entire layer's loss at once.

\begin{prop}[Weighted list bound]\label{prop:weighted-loss}
Assume $m\ge1$ and write $\Delta_W=d-\log W$. Let $B,H,k$ be positive integers satisfying $B^H\ge m$ and $k^2\le2b$. For any final list of at most $K$ strings,
\begin{equation}\label{eq:weighted-loss}
 \Pr(X\text{ in list})\le K2^{k-d}
       +32HB\,2^{(H+1/2)k+b/k-\Delta_W}.
\end{equation}
\end{prop}
\begin{proof}
Use the weighted grids of Theorem~\ref{thm:grid}. At a time of level $\ell$ set the cap to $2^{\ell k}/N$. The test starts at a strictly coarser level or at zero, so the exponent increases by at least $k$. By~\eqref{eq:cross}, the sum $s$ of Lemma~\ref{lem:layer-loss} is at most $2^{Hk-d}W/B^{\ell-1}$. There are at most $B^\ell$ tests at this level. Their combined $s$ is therefore at most $B\,2^{Hk-d}W$, even if the intervals overlap. Apply~\eqref{eq:layer-loss} at each test and sum over the $H$ levels. The last time has level one, so the live list contributes at most $K2^{k-d}$. All estimates hold for each fixed tape and schedule.
\end{proof}

\begin{cor}[Moving horizon]\label{cor:move}
Let $d\le b=o(d^2)$ and $R=(db)^{1/3}$. For each fixed $\eps>0$, uniformly over deterministic sequences of blocks,
\begin{equation}\label{eq:moving-sharp}
 W\le 2^{d-(3+\eps)R}
 \quad\Longrightarrow\quad
 \Pr(\widehat X=X)\le 2^{-\Omega_\eps(R)} .
\end{equation}
In particular, for $s=\cc{12R}$ and $W\le2^{d-s}$ the probability is at most $3\cdot2^{-s/16}$ for all sufficiently large $d$.
\end{cor}
\begin{proof}
With no observations a guess succeeds with probability $2^{-d}$. Otherwise put $q=b/R$ and $h=d/R$. Then $qh=R$, both $q$ and $h$ tend to infinity, and $R=o(d)$. Choose
\[
        H=\cc h,\qquad k=\cc q,\qquad B=\cc{m^{1/H}}.
\]
We have $k^2/b\sim b/R^2=1/h\to0$, so Proposition~\ref{prop:weighted-loss} applies. Since $m\le W\le2^d$, we have $\log B\le R+1$. Also $Hk=R+o(R)$, $k=o(R)$ and $b/k\le R$. Thus the three costs $\log B$, $Hk$ and $b/k$ are each at most $R+o(R)$. With $K=1$, \eqref{eq:weighted-loss} gives
\[
 \Pr(\widehat X=X)\le 2^{-d+o(R)}+2^{3R-\Delta_W+o(R)} .
\]
For $\Delta_W\ge(3+\eps)R$ the second term is at most $2^{-\eps R/2}$ eventually. For $\Delta_W\ge s$ it is at most $2^{-9R+o(R)}$, which also gives the stated numerical estimate.
\end{proof}

\section{Direct comparisons for parity}\label{sec:comparison}

We compare the exponents obtained by substituting $m=\ff{2^{\kappa d}}$ and $b\le cd^2$ in several earlier bounds for clean data. The event being bounded matters. A statement about what a vertex certifies need not bound the probability of a correct final guess. Table~\ref{tab:comparison} summarizes the particular substitutions below. They do not preclude other uses of the same methods.

Three notions are needed. A \emph{point decoder} returns one candidate string. An \emph{affine label} describes a set of candidates given by an affine subspace of $\FF^d$, meaning a translate of a linear subspace. The \emph{codimension} of an affine subspace is $d$ minus its dimension, so a label of codimension $k$ narrows the target down by $k$ independent linear equations. A useful test case is $\kappa=1/2$, where Theorem~\ref{thm:main}(a) covers every fixed $c<1/126$.

\head{What an affine label certifies.}
In Raz's terminology~\cite[Definition 5.2]{raz}, an \emph{affine program} is a branching program in which every vertex $v$ carries a label $w(v)$, an affine subspace that contains every target consistent with some path to $v$. The start vertex is labeled $\FF^d$. For an edge from $v'$ to $v$ that reads the example $(a,y)$, soundness requires
\[
 w(v)\supseteq w(v')\cap\{x:a\cdot x=y\}.
\]
The containment can be strict. For example, take a program that remembers every example and give every vertex the label $\FF^d$. This satisfies the containment on every edge. If the rows have full rank, the identity of the last vertex determines the target even though its label has codimension zero. Thus we need a separate step to turn a bound on the chance of reaching a small label into a bound for a point decoder.

\head{Hitting a label.}
Let $t=ud+O(1)$ for a fixed $0<u<1$. Call an edge \emph{feasible} if the intersection on the right-hand side above is nonempty. Along a feasible edge the codimension of the label grows by at most one, because $w(v)$ contains the intersection and intersecting with one equation lowers the dimension by at most one. Redirect infeasible edges to a sink labeled $\FF^d$. Stop a path when it first reaches codimension $t$, making that vertex a leaf. Delete unreachable vertices. This adds no vertex of codimension $t$, since $t\ge1$, and every remaining label has dimension at least $d-t$. Because the codimension grows by at most one along each edge, every path that ends at a label of codimension above $t$ passes through a vertex of codimension exactly $t$.

For a program with this minimum label dimension, Raz's Lemma~7.1~\cite{raz} bounds the probability, over a uniform target and clean uniform examples, that the computation path reaches one particular vertex $v$ of codimension $t$ by
\[
 D_t=m^t\,2^{t(2t-d)-t(t-1)/2}.
\]
An affine program of width $2^b$ has at most $m2^b$ such vertices. The union bound over them gives
\[
 \log(m2^bD_t)\le
 \bigl(c-u(1-\kappa)+3u^2/2\bigr)d^2+O(d).
\]
The quadratic expression in $u$ is minimized at $u=(1-\kappa)/3$, where it equals $c-(1-\kappa)^2/6$. Hence the probability of ever reaching a label of codimension $t$ is exponentially small whenever $c<(1-\kappa)^2/6$. At $\kappa=1/2$ this permits $c<1/24$, but only for the event of hitting a label.

\head{Transferring a point decoder.}
Now consider a general program with a point decoder and success probability $p_{\rm succ}$. Regard each guess as an affine subspace of dimension zero. In Raz's simulation~\cite[Lemma~6.1]{raz}, let $r$ be the simulation parameter, $d/2\le r\le d$, and take threshold dimension $d-t$. The resulting affine program has two guarantees. First, with probability at least
\[
 p_{\rm succ}-4m\,2^{d/2-r}-2^{t-d}
\]
its output label has dimension strictly below $d-t$. Second, for every dimension $k<d$ the number of vertices with a label of that dimension is at most
\[
 4d\,2^{\sum_{i=0}^{d-k-1}(r-i/2)}\,m2^b,
\]
which at $k=d-t$ equals $4d\,2^{tr-t(t-1)/4}\,m2^b$. By the truncation above, every path counted by the first guarantee passes through a vertex of codimension $t$. Combining the two guarantees with the bound $D_t$ for each such vertex yields
\[
 p_{\rm succ}\le
 \underbrace{4m\,2^{d/2-r}+2^{t-d}}_{\text{error of the transfer}}
 +\underbrace{4d\,2^{tr-t(t-1)/4}\,m2^b}_{\text{vertices after the transfer}}\,D_t .
\]
At $m=\ff{2^{d/2}}$ the choice $r=d$ makes the first error term as small as possible, but $4m2^{-d/2}$ then tends to $4$. This already exceeds one, so the transfer bound is vacuous at the half exponent.

For $\kappa<1/2$ we can make the first error term exponentially small by taking $r/d\ge1/2+\kappa+\xi$ for a fixed sufficiently small $\xi>0$. An exponential bound requires such a margin. Taking equality up to rounding, the coefficient of $d^2$ in the logarithm of the last term is at most
\[
 c-u(1-\kappa)+\tfrac32u^2
   +u(1/2+\kappa+\xi)-\tfrac14u^2
 =c-u(1/2-2\kappa-\xi)+\tfrac54u^2 .
\]
When $1/2-2\kappa-\xi>0$, this expression is minimized at $u=\tfrac25(1/2-2\kappa-\xi)$, with value $c-\tfrac15(1/2-2\kappa-\xi)^2$. Taking $\xi$ small enough gives the sufficient range $\kappa<1/4$ and $c<(1/2-2\kappa)^2/5$. These are limits of this particular substitution. Theorem~\ref{thm:main}(a) works directly with the vertices of the original program instead of simulating an affine program. At the half exponent it bounds the success of a point decoder for every fixed $c<1/126$.

\subsection{A Fourier condition}
For a target uniform on a set $T\subseteq\FF^d$, the Fourier coefficient at $a$ is $\E[(-1)^{a\cdot X}]$. For the full cube it vanishes at every nonzero $a$, since flipping one selected bit reverses the sign. For $0<\eps<1$ the only row index whose coefficient has absolute value greater than $\eps$ is therefore $a=0$. In the normalization of Kol, Raz and Tal~\cite[ECCC version, Theorem~1]{krt} both the coefficient and its threshold carry an additional factor $2^{-d}$. With dimension $d$, width at most $2^b$, a positive integer $k$, $\eps\in(2^{-4d},1)$ and $r=\log(1/\eps)$, their bound becomes
\[
 p_{\rm succ}\le 2^{k+6}m\sqrt{\eps}+m\,2^{3k+3-d}
       +2d\,2^b\,m^{k+1}2^{-k(d-r-2k)} .
\]
The final term follows directly from Theorem~1 and the calculation in Section~9 of~\cite{krt}. The dimension parameter $d$ here replaces their $n$, while our $2^b$ bounds their width parameter. In particular the width enters linearly. Substitute $k=\ff{ud}$ with $u>0$ and $\eps=2^{-\lambda d}$ with $0<\lambda<4$. The respective strict conditions for exponential decay of the three terms are
\[
  \lambda>2(u+\kappa),\qquad \kappa+3u<1,\qquad c<u(1-\kappa-\lambda-2u).
\]
As $\lambda$ decreases to $2(u+\kappa)$ the last right-hand side tends to $u(1-3\kappa-4u)$. For $\kappa<1/3$ this is maximized at $u=(1-3\kappa)/8$, which also satisfies the second condition. The resulting sufficient range is $c<(1-3\kappa)^2/16$.

\begin{table}[!ht]
\centering
\small
\begin{tabularx}{\linewidth}{@{}l>{\raggedright\arraybackslash}X>{\raggedright\arraybackslash}X@{}}
\toprule
Source and estimate & Range from the direct substitution & At $\kappa=1/2$ \\
\midrule
Raz, Lemma 7.1~\cite{raz} & $c<(1-\kappa)^2/6$ for an affine-label event & $c<1/24$ for reaching a label \\
Raz, Lemmas 6.1 and 7.1~\cite{raz} & $\kappa<1/4$, $c<(1/2-2\kappa)^2/5$ & The transfer error bound tends to four \\
Kol--Raz--Tal, Theorem 1~\cite{krt} & $\kappa<1/3$, $c<(1-3\kappa)^2/16$ & Outside the range of this substitution \\
Theorem~\ref{thm:main}(a) here & Every fixed $0<\kappa<1$, $c<c(\kappa)$ & $c<1/126$ for point recovery \\
\bottomrule
\end{tabularx}
\caption{Comparison for clean examples with $m=\lfloor2^{\kappa d}\rfloor$ and $b\le cd^2$. The earlier ranges are sufficient conditions obtained from the stated parameter choices. Other uses of the earlier methods may give different ranges.}
\label{tab:comparison}
\end{table}

\subsection{Norm bounds}
Raz~\cite{raz17} and Garg, Raz and Tal~\cite[arXiv version, Claim~4.12]{grt} bound the evolution of moments as paths merge. For parity take the matrix $M_{a,x}=(-1)^{a\cdot x}$. Orthogonality gives $MM^{\mathsf T}=2^d I$. Its largest singular value, or operator norm for Euclidean vectors, is therefore $2^{d/2}$. Theorem~1 of~\cite{raz17} applies for a sufficiently small constant sample exponent.

For a more quantitative comparison, normalize the inner product and norms by uniform expectation over targets, so $\langle f,g\rangle=2^{-d}\sum_x f(x)g(x)$ and $\|f\|_j=(2^{-d}\sum_x|f(x)|^j)^{1/j}$. In~\cite[Definition~2.1]{grt}, the $(K,L)$-$L_2$-extractor condition with error $2^{-R}$ requires that for every nonzero $f\ge0$ with $\|f\|_2/\|f\|_1\le2^L$, at most a $2^{-K}$ fraction of rows satisfy
\[
 |\langle M_a,f\rangle|/\|f\|_1\ge 2^{-R}.
\]
To interpret the ratio, normalize $f$ to have uniform average one. It then equals $2^d$ times a probability mass function, and the ratio is the absolute bias of parity $a$ under that law. For sufficiently large $K,L,R$ with $L\le d$, fix $1/100<c_0<2/3$ and $\sqrt{3c_0/2}<\gamma<1$. Theorem~1 of~\cite{grt} bounds success by $O(2^{-r})$ at width at most $2^{c_0KL}$ and length at most $2^r$, where
\[
 r=\min\{R/2,(1-\gamma)K/2,(1-\gamma)L/2-1\}.
\]
For parity these parameters satisfy $K+2L+2R\le d+2$. Indeed, mix the uniform prior with weight $1-2^{-R}$ and the uniform law on a linear subspace of codimension $h=\min(d,\ff{2L+2R}-1)$ with weight $2^{-R}$. The squared norm ratio of its density is $1+2^{-2R}(2^h-1)\le2^{2L}$. Each of the $2^h$ rows orthogonal to the subspace has bias at least $2^{-R}$, including the zero row, whose bias is one. Thus $K\le d-h$ and $K>0$ rules out $h=d$. Since $2R\ge4r$, $K\ge2r/(1-\gamma)$ and $2L\ge(4r+4)/(1-\gamma)$, we obtain
\[
 4r+\frac{6r+4}{1-\gamma}\le d+2.
\]
This direct substitution also stops short of the half exponent.

\section{Limits of two checkpoint estimates}\label{sec:checkpoint-limit}
In clean parity learning, could we improve the constants in Corollary~\ref{cor:move} and Theorem~\ref{th:ratio} by moving the checkpoints or changing the caps? We allow an arbitrary earlier starting time for each test. The answer below concerns two explicit numerical estimates. A proof that uses more information about the states may evade both.

Take $d\le b=o(d^2)$, $1\le m\le2^d$ and $\Delta=d-\log m$. As before, $R=(db)^{1/3}$ and $q=b/R$. At time $t$ let the cap be $2^{a_t-d}$, with $a_0=0$ and $0\le a_t\le d$. Choose an integer time $0\le p_t<t$ with $k_t=a_t-a_{p_t}>0$. Give time $t$ a budget $\delta_t>0$, with $\sum_{t=1}^m\delta_t\le1$. Put
\[
 s_t=2^{-d}\sum_{p_t\le i<t}2^{a_i},\qquad D_t=\log(\delta_t/s_t).
\]
Require at least one of the following tests at each positive time, with the integer chosen separately at each test.
\begin{align}
 2^{-k_t}\prod_{i=0}^{j-2}(2^{-k_t}+2^{i-D_t})&<2^{-b}
                    &&(j\ge1),\label{eq:test-moment}\\
 uD_t-u(u-1)/2&>b &&(1\le u\le k_t+1).\label{eq:test-steps}
\end{align}
The first is the right side of~\eqref{eq:one-vertex} at mass $\delta_t$. The comparison with $2^{-b}$ accounts for the number of vertices at a time. The second relaxes Lemma~\ref{lem:steps}. Its starting factor requires $2^{k_t}\ge(2+\eta)^{u-1}/(1-\eta)$. At mass $\delta_t$ the parity variance estimates give sums $2(2+\eta)^{u-i}s_t/((1-\eta)\delta_t)$ for $1\le i\le u$. Dropping the prefactor in~\eqref{eq:steps} and replacing these sums by $2^{u-i-D_t}$ gives~\eqref{eq:test-steps}. Passing a numerical test alone makes no assertion about final coverage.

\begin{prop}\label{prop:test-limit}
If such choices exist along a sequence with $\Delta/R\to\lambda<\infty$, then $\lambda\ge3$. For $\lambda>3$ take $x$ as in Theorem~\ref{th:ratio}, and for $\lambda=3$ put $x=1$. Then
\[
                     \liminf a_m/q\ge1/(\lambda-x).
\]
\end{prop}
\begin{proof}
Both tests imply
\[
 D_t>0,\qquad k_t\ge1/2,\qquad b<(k_t+1)(D_t+2).
\]
Indeed $D_t\le d\le b$ and $k_t\le d$. Beyond the initial $k_t$, the negative logarithm in~\eqref{eq:test-moment} has at most $\max(0,\cc{D_t})$ positive contributions, each at most $k_t$. This forces $D_t>0$ and $k_t>b/(d+2)\ge1/2$ for $d\ge2$. The second test needs $u\ge2$ and $uD_t>b$.

Group $0,\ldots,m-1$ by the integer part of $a_i$. A largest class $S$ has $L\ge m/(d+1)$ members with common integer part $A$. For $J\in S$, $J\ge t$, put
\[
 n_t=|S\cap[p_t,t)|,\qquad r_t(J)=1+|S\cap[t,J)|.
\]
For each $t$ the ranks $r_t(J)$ are distinct positive integers. Excluding those $J$ with $r_t(J)<L\delta_t/4$ for any $t\le J$ removes at most $L/4$ choices. Choose a remaining $J$ in the last half of $S$.

Follow $t\mapsto p_t$ from $J$ to zero. Since $r_{p_t}(J)=r_t(J)+n_t$, the quantities $y_t=\log(1+n_t/r_t(J))$ sum to $\log r_0(J)\ge\log L-1$. There are at most $2d$ jumps because the $k_t$ sum to $a_J\le d$. Terms with $n_t/r_t(J)<1/(4d)$ sum to less than one by $\ln(1+v)\le v$. On each remaining edge use $s_t\ge2^{A-d}n_t$ and $\delta_t\le4r_t(J)/L$. Since $1+r_t(J)/n_t\le4d+1$, this gives
\[
 D_t+2\le w-y_t,\qquad
 w=\Delta-A+\log(d+1)+4+\log(4d+1).
\]
There are remaining edges since $\log L\sim d$. Thus $0<w<b$ eventually, using $\Delta=O(R)=o(b)$. With $v=k_t+1>b/w$,
\[
 y_t<w-b/v\le \frac{w^2v}{4b}\le\frac{w^2k_t}{4(b-w)} .
\]
The middle inequality is $(wv-2b)^2\ge0$. Summing gives $4(b-w)(\log L-2)\le w^2(A+1)$. Now $A=O(R)$. Along any subsequence with $A/R\to z$, divide by $R^3=db$ to obtain
\[
               4\le z(\lambda-z)^2,\qquad 0\le z\le\lambda .
\]
The inequality forces $0<z<\lambda$. Hence $\lambda\ge z+2/\sqrt z\ge3$. At $\lambda=3$ equality forces $z=1$. For $\lambda>3$ every such $z$ is at least $x$.

Finally the chain from $m$ to zero partitions $[0,m)$ into at most $2d$ intervals. One contains at least $L/(2d)$ members of $S$. On that edge $D_t\le\Delta-A+O(\log d)$ since $\delta_t\le1$, and $k_t\le a_m$. Consequently
\[
 \frac{a_m+1}{q}>\frac{R}{\Delta-A+O(\log d)+2}.
\]
Using $\liminf A/R\ge x$ and $q\to\infty$ proves the assertion.
\end{proof}

The constants are limiting values for these tests. Use the caps in the proof of Theorem~\ref{th:ratio}. For each time let $k'$ be its guaranteed jump, $k_0$ or $k$, and take $\delta_t=32s_t2^{b/k'+k'/2}$. The loss calculation in~\eqref{eq:two-losses} gives $\sum_t\delta_t=o(1)$. Since $(k')^2\le2b$, we have $D_t\ge k'$. With $j=\ff{D_t}$ the product estimate~\eqref{eq:vertex-rounded} bounds the left side of~\eqref{eq:test-moment} by $30\cdot32^{-k'}2^{-b}<2^{-b}$. A larger actual jump only decreases it. Thus every fixed $\lambda>3$ is possible and $a_m/q$ can approach $1/(\lambda-x)$ from above.

\head{A finite bound at the boundary.}
For clean parity put $h=d/R$, so $qh=R$, $q/h=b/d\ge1$ and $b=hq^2$. Suppose $h\ge16$ and $\Delta\ge3R$. We claim that every list of size at most $K$ satisfies
\[
       \Pr(X\text{ in list})\le K2^{k_0-d}+2^{1-q},
       \qquad k_0=\cc{q(1/2+1/h)}.
\]
Use~\eqref{eq:two-losses} with $H=\ff h$, $k=\cc q$ and $B=\cc{m^{1/H}}$. Since $q\ge h\ge16$, we have $k_0\le k$, $k^2\le2b$ and $A=k_0+Hk\le R+2q\le d$.

Write $\theta=h-H$ and $e=k-q$, both in $[0,1)$. The terms linear in $e$ cancel when we combine the two costs of an intermediate test. We get
\begin{align*}
 Hk+b/k&=2R-\theta q-\theta e+he^2/k\le 2R-\theta q+1,\\
 \log B&\le (d-3R)/H+1=R-(3-\theta)R/H+1
                 \le R-(3-\theta)q+1.
\end{align*}
For the final test, $b/k_0\le2R-4R/(h+2)\le2R-32q/9$. Let $E_0,E_1$ be the base-two logarithms of the final and intermediate error terms in~\eqref{eq:two-losses}. Using $Hk\le R+h$, $k_0\le9q/16+1$ and $\log H\le q/4$ gives
\begin{align*}
 E_0&=5+A-\Delta+b/k_0+k_0/2\\
    &\le 13/2+h+(27/32-32/9)q\le-q,\\
 E_1&=5+A-\Delta+\log(HB)+b/k+k/2\\
    &\le 17/2+\log H-31q/16\le-q .
\end{align*}
Adding the two contributions proves the claim.

Now suppose $\Delta/R\to3$ with $\Delta\ge3R$ eventually and $d\le b=o(d^2)$. Then $h,q\to\infty$ and $k_0/q\to1/2$. The budgets $\delta_t$ above sum to at most $2^{1-q}$ and pass~\eqref{eq:test-moment}. Thus the final cap meets the limiting lower bound in Proposition~\ref{prop:test-limit}. For coverage $\pi$, the finite inequality requires $K\ge(\pi-2^{1-q})2^{d-k_0}$. The construction of Section~\ref{sec:ratio-proof} still stores $(1/3+o(1))q$ independent equations with probability tending to one. Hence
\[
  1/3\le\liminf G_\pi/q\le\limsup G_\pi/q\le1/2 .
\]
This includes exact equality $\Delta=3R$ when attainable. The optimal list coefficient and the general case of approach from below remain open.

\end{document}